%% file: main.tex
\documentclass{article}

\usepackage{microtype}
\usepackage{graphicx}
\usepackage{subcaption}
\usepackage{booktabs}
\usepackage{array}
\newcolumntype{L}[1]{>{\raggedright\arraybackslash}p{#1}}
\usepackage{multirow}
\usepackage{placeins}
\usepackage{xcolor}
\usepackage{tikz}
\usetikzlibrary{arrows.meta,positioning,calc,fit,backgrounds}
\usepackage{pgfplots}
\pgfplotsset{compat=1.17}

\usepackage{hyperref}

\usepackage[preprint]{icml2026}

\usepackage{amsmath}
\usepackage{amssymb}
\usepackage{mathtools}
\usepackage{amsthm}
\usepackage{bm}
\usepackage[capitalize,noabbrev]{cleveref}

\theoremstyle{plain}

\newtheorem{proposition}{Proposition}

\newtheorem{corollary}{Corollary}
\theoremstyle{definition}

\theoremstyle{remark}

\newcommand{\gj}{Gemjev}
\newcommand{\gjeg}{Gemjev-EG2}
\newcommand{\egtwo}{EG2}
\newcommand{\egl}{EG2-L}
\newcommand{\egn}{EG2-N}
\newcommand{\score}{\textsc{score}}
\newcommand{\noul}{\textsc{noul}}
\newcommand{\choice}{\textsc{choice}}
\newcommand{\tok}[1]{\texttt{#1}}
\newcommand{\RMS}{\operatorname{RMS}}
\newcommand{\LN}{\operatorname{LN}}
\newcommand{\silu}{\operatorname{SiLU}}
\newcommand{\gelu}{\operatorname{gelu}}
\newcommand{\softmax}{\operatorname{softmax}}
\newcommand{\Ctx}{\mathcal{C}}
\newcommand{\Dec}{\mathcal{D}}
\newcommand{\Enr}{\mathcal{E}}
\newcommand{\R}{\mathbb{R}}
\newcommand{\monomos}{Mono-MOS}
\newcommand{\spatialmos}{Spatial-MOS}

\definecolor{ctxblue}{HTML}{AECBFA}
\definecolor{enrpurple}{HTML}{D7AEFB}
\definecolor{decgreen}{HTML}{A8DAB5}
\definecolor{selfgreen}{HTML}{188038}
\definecolor{maskgray}{HTML}{F1F3F4}
\definecolor{newred}{HTML}{C5221F}
\definecolor{newfill}{HTML}{FCE8E6}
\definecolor{frozenfill}{HTML}{ECEFF1}
\definecolor{trainfill}{HTML}{E8F0FE}
\definecolor{trainline}{HTML}{1A73E8}
\definecolor{egfill}{HTML}{E6F4EA}
\definecolor{egline}{HTML}{188038}
\definecolor{decfill}{HTML}{FEEFC3}
\definecolor{decline}{HTML}{E37400}
\definecolor{spkfill}{HTML}{F3E8FD}
\definecolor{spkline}{HTML}{9334E6}
\definecolor{plotblue}{HTML}{1A73E8}
\definecolor{plotorange}{HTML}{E8710A}
\definecolor{plotgreen}{HTML}{188038}
\definecolor{plotred}{HTML}{C5221F}
\definecolor{plotpurple}{HTML}{9334E6}
\definecolor{plotgray}{HTML}{5F6368}

\icmltitlerunning{Extensible Single-Pass Audio Decisions with Typed Decision Tokens}

\begin{document}

\twocolumn[
  \icmltitle{Gemjev-EG2: Extensible Single-Pass Audio Decisions\\
    with Typed Decision Tokens on EmbeddingGemma 2}

  \icmlsetsymbol{equal}{*}

  \begin{icmlauthorlist}
    \icmlauthor{Chandan K A Reddy}{goog}
    \icmlauthor{Artem Dementyev}{goog}
    \icmlauthor{Bala Manikya Prasad Puram}{goog}
  \end{icmlauthorlist}

  \icmlaffiliation{goog}{Google LLC}

  \icmlcorrespondingauthor{Chandan K A Reddy}{\mbox{chandanka@google.com}}

  \icmlkeywords{audio, speech quality, speaker verification, multi-task learning,
    decision tokens, attention masks, embedding models, task addition,
    anti-spoofing, ICML}

  \vskip 0.3in
]

\printAffiliationsAndNotice{}

\begin{abstract}
A phone often needs many decisions about the same audio clip: quality ratings,
speaker verification, and whether there is background noise, of what type, and
at what signal-to-noise ratio (SNR). We present \gjeg{}, which answers 17 such
decisions in one non-autoregressive forward pass of EmbeddingGemma~2 (\egtwo{}),
an open on-device multimodal embedding model whose audio tower we find to be
bit-identical to the Gemma~4 E2B audio encoder. \gj{} appends one learned
decision token per decision to the audio tokens; a decision mask lets each token
read only the shared context and itself, and typed readouts return scores,
binary margins or class distributions. We prove that the mask makes the model
extensible: the context never depends on which decisions are asked, each
decision depends only on the context and its own token, and an enrollment
reaches only the verification decision. On the full \egtwo{} trunk, appending an
18th decision changes the 17 existing outputs by at most $1.3\cdot10^{-12}$,
against a 38\% relative change when decision tokens attend to each other. With
speaker- and source-disjoint splits the model reaches a mean Pearson correlation
of 0.770 on nine spatial and 0.864 on four mono quality dimensions, 1.85\%
VoxCeleb1-O equal error rate (EER), 87.5\% noise-type accuracy and 1.14\,dB SNR
error from the waveform alone. Adding spoofed-speech detection to the trained
model leaves every existing output unchanged and reaches 13.9\% EER on ASVspoof~5
attacks and codecs unseen in training.
\end{abstract}

\input{sections/01_introduction}
\input{sections/02_related}
\input{sections/03_method}
\input{sections/04_guarantees}
\input{sections/05_experiments}
\input{sections/06_addon}
\input{sections/07_discussion}

\section*{Impact Statement}

This paper presents a method for answering several audio decisions about a clip
in one forward pass, including speaker verification and, as an added decision,
spoofed-speech detection. Speaker verification can support personalization, and
it can also be misused for surveillance or to identify people
without consent; verification systems also make errors that may affect some
groups of speakers more than others, and our evaluation does not measure such
differences. A spoofing detector with a 14\% equal error rate on unseen attacks
and codecs is not a security guarantee: it misses some spoofed speech and flags
some genuine speakers. The enrollment-isolation property we prove limits where an
enrollment can influence the model's outputs, which may make privacy reviews of
on-device deployments easier. The quality and noise decisions have no specific
societal risks beyond those common to audio analysis. The models we build on are
released under the Apache~2.0 license and ASVspoof~5 under ODC-By~1.0;
deployments should follow the usage policies of those releases.

\bibliography{references}
\bibliographystyle{icml2026}

\newpage
\appendix
\onecolumn
\input{sections/appendix}

\end{document}

%% file: sections/01_introduction.tex
\section{Introduction}
\label{sec:intro}

A phone that records a voice clip often needs several decisions about it at
once. A call-quality monitor needs mean opinion scores (MOS); a spatial-audio
pipeline needs perceptual ratings of a stereo capture; voice match needs to know
whether the talker is the enrolled user; noise-aware processing needs to know
whether there is background noise, of what type, and at what signal-to-noise
ratio (SNR). Each of these is usually a separate specialist network with its own
front end, memory footprint and release process, and every new product
requirement adds another model.

Two general alternatives exist. A \emph{shared encoder with independent heads}
pools frozen features over time and fits one small head per task
\citep{yang2021superb}. It is cheap and additive, but every head sees the same
pooled statistics and cannot look at where in time its evidence lies: noise
between words, an intermittent truck, a click. An \emph{audio language model
that answers in text} \citep{chu2023qwenaudio,tang2024salmonn,gong2024ltu} is
general, but each answer takes many sequential decoding steps, continuous targets
such as MOS or SNR must be discretized, and fine-tuning for a new task can move
every other answer.

Jev \citep{qwenaudiojev2026} reads each answer from a hidden state with a
\emph{typed} head instead of decoding it as text: a \score{} head returns an
expectation over ordinal anchors, a \noul{} head a binary margin and a \choice{}
head a categorical distribution. \gj{} applies this idea with one learned
\emph{decision token} per decision and a \emph{decision mask} that lets each
decision token read the shared audio context and itself, and nothing else. The
mask is the subject of this paper. It makes every answer exactly independent of
every other answer, so the model is \emph{extensible}: a new decision is a new
token, it cannot disturb existing decisions, and it costs one token of compute in
a pass that is shared anyway.

We host the design on EmbeddingGemma~2 (\egtwo{}) \citep{embeddinggemma2_2026},
an open (Apache~2.0) multimodal embedding model for phones and laptops. Its text
backbone is a 24-layer encoder pre-trained with bidirectional attention, which is
how a decision trunk is used. We also find that its audio tower is tensor for
tensor the Gemma~4 E2B Conformer \citep{gemma4_2026} that \gj{} freezes (271 of
271 non-scalar tensors are bit-identical), so one public release supplies both
the audio encoder and the trunk, and a device that ships \egtwo{} already carries
\gj{}'s largest components.

With splits that keep speakers and source recordings disjoint, the model reaches
0.770 and 0.864 mean correlation on spatial and mono quality, 1.85\% VoxCeleb1-O
equal error rate (EER), 87.5\% noise-type accuracy and 1.14\,dB SNR error.
Ablations show that the trunk lowers the SNR error by 0.31\,dB and raises
noise-type accuracy by 4.5 points over pooled features, while quality does not
need it; that \egtwo{}'s native audio interface loses 0.04 correlation on spatial
quality because it discards low-level acoustic cues; and that a frozen \egtwo{}
trunk keeps quality and verification accuracy. Finally, we test extensibility on
a trained model: spoofed-speech detection, added after training with every
existing parameter frozen, leaves the existing outputs unchanged on real
recordings and reaches 13.9\% EER on unseen attacks and codecs, better than
training it jointly with the other tasks.

\paragraph{Contributions.}
\begin{enumerate}
  \item A verified port of the public \egtwo{} text backbone (136{,}391{,}704 of
        136{,}391{,}704 parameters loaded) used as a bidirectional decision trunk
        over a frozen Conformer that is bit-identical to \egtwo{}'s own audio
        tower, with two audio interfaces into it (\cref{sec:method}).
  \item Five properties of the decision mask with proofs, verified at full scale
        on \egtwo{}'s public weights and contrasted with query designs that lack
        them, and a zero-regression protocol for adding decisions
        (\cref{sec:guarantees}).
  \item An evaluation of 17 decisions in six task families on speaker- and
        source-disjoint splits, with pretrained, random, frozen and no-trunk
        controls, two audio interfaces and two training recipes
        (\cref{sec:experiments}).
  \item A decision added after training, spoofed-speech detection, that leaves
        every existing output unchanged, checked on trained checkpoints and
        compared with joint training (\cref{sec:addon}).
\end{enumerate}

%% file: sections/02_related.tex
\section{Related Work}
\label{sec:related}

\begin{table}[t]
  \caption{The 17 decisions. Slot $k$ is the index of the decision token.
  \cref{sec:addon} adds an 18th decision after training.}
  \label{tab:tasks}
  \centering
  \begin{small}
  \setlength{\tabcolsep}{3pt}
  \begin{tabular}{@{}llll@{}}
    \toprule
    Family & Decisions & Type & Slots \\
    \midrule
    \monomos{} & 4 MOS $\in[1,5]$ & \score{}, 9 anchors & 0--3 \\
    \spatialmos{} & 9 MOS $\in[1,5]$ & \score{}, 9 anchors & 4--12 \\
    VoiceAuth & same speaker? & \noul{} + cosine & 13 \\
    Noise detection & noise present? & \noul{} & 14 \\
    Noise type & 6 classes & \choice{} & 15 \\
    Blind SNR & dB & \score{}, 21 anchors & 16 \\
    \midrule
    \textcolor{newred}{Spoofed speech} & spoofed? & \noul{} & 17 \\
    \bottomrule
  \end{tabular}
  \end{small}
\end{table}

\paragraph{Typed readouts and decision queries.}
Qwen-Audio-Jev \citep{qwenaudiojev2026} reads \choice{}, \noul{} and \score{}
answers from question-conditioned states of an audio LLM, about $20\times$ faster
than autoregressive decoding. Expectation readouts over ordinal levels improve
quality prediction \citep{wu2024qalign,you2025deqa}. Learned queries are standard
readouts in vision and multimodal models: DETR's object queries
\citep{carion2020detr}, Perceiver~IO \citep{jaegle2022perceiverio}, the
Q-Former of BLIP-2 \citep{li2023blip2} and registers \citep{darcet2024registers}.
In these designs the queries attend to each other, so adding or removing one
query changes every other query's output. ML-Decoder \citep{ridnik2023mldecoder}
removes self-attention between queries without loss of accuracy, and attention
pooling with learned seeds \citep{lee2019settransformer} reads a set with
independent queries; both read fixed features in one or two attention layers.
Parallel Context Windows \citep{ratner2023pcw} reuse position indices across
blocks, which motivates our shared decision position.

\paragraph{Embedding models as backbones.}
EmbeddingGemma \citep{vera2025embeddinggemma} and EmbeddingGemma~2
\citep{embeddinggemma2_2026} are bidirectional Gemma-family encoders trained to
produce pooled embeddings with Matryoshka output sizes
\citep{kusupati2022matryoshka}. CLAP \citep{elizalde2023clap} and ImageBind
\citep{girdhar2023imagebind} also produce pooled audio representations. We use an
embedding model as a trunk whose per-token states are read by decision tokens.

\paragraph{Adding tasks without forgetting.}
Adapters \citep{houlsby2019adapters}, prefix tuning \citep{li2021prefix}, prompt
tuning \citep{lester2021prompt} and LoRA \citep{hu2022lora} add a few parameters
per task to a frozen backbone; side-tuning \citep{zhang2020sidetuning} and
progressive networks \citep{rusu2016progressive} add task-specific branches, and
elastic weight consolidation \citep{kirkpatrick2017ewc} limits catastrophic
forgetting \citep{mccloskey1989catastrophic}. These methods either run one task
per forward pass or protect old tasks approximately. Our frozen-base add-on is
closest to prompt tuning with a task head; the mask makes it exact when many tasks
share one pass.

\paragraph{Speech quality, speaker verification, noise and spoofing.}
DNSMOS P.835 \citep{reddy2022dnsmos}, NISQA \citep{mittag2021nisqa} and UTMOS
\citep{saeki2022utmos} predict MOS from pooled or self-supervised features, and
histogram targets \citep{imani2018distributional,farebrother2024stop} optimize
better than point regression. Most spatial audio quality models are intrusive and
need a reference
\citep{flessner2017bamq,flessner2019mobiq,narbutt2020ambiqual,manocha2022saqam,binaqual2025}.
ECAPA-TDNN \citep{desplanques2020ecapa} with score normalization
\citep{matejka2017asnorm} reaches 0.87--1.01\% EER on VoxCeleb1-O; fine-tuned
self-supervised encoders reach 0.38\% \citep{chen2022wavlm}; ASR-pretrained
Conformers become strong verifiers once fine-tuned with speaker labels
\citep{zhang2022mfaconformer,cai2023asrconformer}. Brouhaha
\citep{lavechin2023brouhaha} estimates SNR jointly with voice activity, and
Whisper-AT \citep{gong2023whisperat} reads audio events from an ASR encoder.
Spoofed-speech detectors are benchmarked by the ASVspoof challenges; on
ASVspoof~5 \citep{wang2024asvspoof5} the RawNet2 \citep{tak2021rawnet2} and AASIST
\citep{jung2022aasist} baselines exceed 29\% EER, and self-supervised front ends
with data augmentation \citep{tak2022wav2vec,tak2022rawboost} are a strong recipe.

%% file: sections/03_method.tex
\section{Gemjev-EG2}
\label{sec:method}

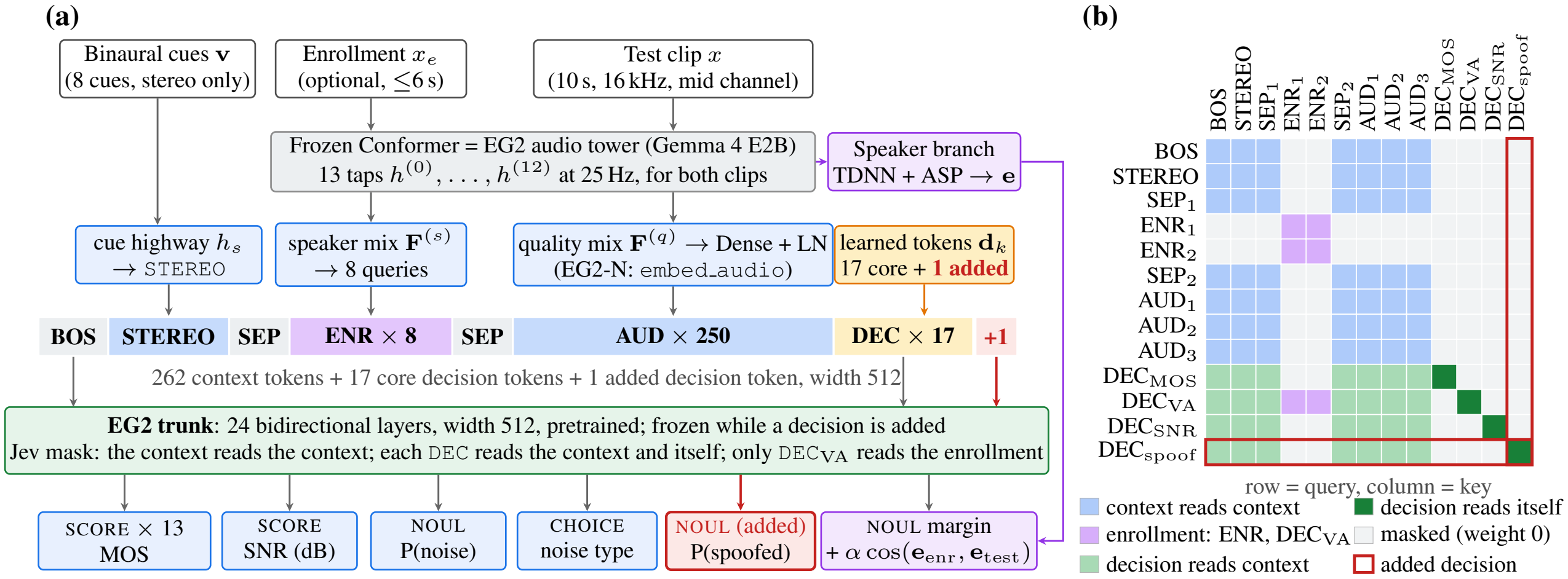
\begin{figure*}[t]
  \centering
  \input{figures/overview}
  \caption{\textbf{(a)} \gjeg{}. One pass of the \egtwo{} trunk over the clip
  produces all typed decisions. Pooled \emph{highway} features ($h_q$, $h_a$,
  $h_s$; \cref{sec:readouts}) bypass the trunk and also feed the heads; the
  speaker branch bypasses the trunk and contributes the cosine of the
  verification decision. Red: a decision added after training (spoofed speech,
  \cref{sec:addon}), with its own token and head. \textbf{(b)} The Jev decision
  mask for a toy sequence with two enrollment tokens, three audio tokens, three
  trained decision tokens and the added decision. The added token's column is
  masked in every other row, so no existing token can read it.}
  \label{fig:overview}
\end{figure*}

\subsection{Tasks and Outputs}
\label{sec:tasks}

The input is a 10-s, 16-kHz clip $x$: the mid channel $(L+R)/2$ of a stereo
capture, or a mono recording. A stereo clip also comes with 8 binaural cues
$\mathbf{v}$ computed from its two channels (\cref{app:data}). For verification
there is an optional enrollment clip $x_e$ of up to 6\,s. The model returns the 17
decisions of \cref{tab:tasks}. Each training example carries labels for one task
family; missing labels are masked out of every loss and metric.

\subsection{EmbeddingGemma 2 and Its Audio Tower}
\label{sec:eg2}

\egtwo{} \citep{embeddinggemma2_2026} maps text, images, video and audio into one
768-dimensional space with 740M parameters: a 270M text model (a 130M transformer
plus a 140M token-embedding table), a 170M vision encoder and a 300M audio
encoder. Its text backbone is a 24-layer bidirectional transformer of width 512
with a 5:1 pattern of sliding-window and global attention, QK- and V-norm, rotary
position embeddings (RoPE) \citep{su2024roformer} and \emph{projection-only
per-layer embeddings} (PLE): per-layer inputs computed from the input embeddings
instead of looked up by token identity.

\paragraph{\egtwo{}'s audio tower is our encoder.}
All 271 non-scalar tensors of \egtwo{}'s audio tower (304{,}824{,}608 values,
including its 1024$\to$1536 output projection) occur bit-identically, in bfloat16
and in any layout, in the Gemma~4 E2B audio encoder \citep{gemma4_2026} that \gj{}
freezes. Both models also share the log-mel front end. \egtwo{}'s trunk was
therefore pre-trained on audio tokens computed from the last layer of the encoder
we use:
\begin{equation}
  \mathbf{a}_t = W_a^{\top}\RMS\bigl(W_o\,h^{(12)}_t + b_o\bigr),
  \label{eq:native}
\end{equation}
where $(W_o, b_o)$ is the Conformer's output projection and
$W_a\in\R^{1536\times512}$ is \egtwo{}'s \texttt{embed\_audio}. We use the public
release and verify the port of its text backbone against a NumPy transcription of
the reference implementation (relative error $2\cdot10^{-4}$; \cref{app:port}).

\subsection{Encoder, Token Sequence and Decision Mask}
\label{sec:mask}

\paragraph{Frozen encoder and layer mixtures.}
The encoder is the 12-layer Gemma~4 E2B Conformer \citep{gulati2020conformer}
(width 1024, 303.3M parameters), frozen. It turns 128-band log-mel frames into
tokens at 25\,Hz through $4\times$ convolutional sub-sampling, and each layer uses
local self-attention over the current and previous 12 frames. We expose all 13
intermediate representations $h^{(0)},\dots,h^{(12)}$ and combine them with
learned softmax \emph{layer mixtures}, one for quality and noise ($u=q$) and one
for speaker identity ($u=s$):
\begin{equation}
  \mathbf{F}^{(u)}_t = \sum_{\ell=0}^{12}
  \frac{\exp(a^{(u)}_\ell)}{\sum_{j}\exp(a^{(u)}_j)}\,
  \frac{h^{(\ell)}_t}{\RMS(h^{(\ell)}_t)},
  \label{eq:mix}
\end{equation}
with $\RMS(h)=(\tfrac{1}{1024}\sum_c h_c^2+\epsilon)^{1/2}$. Speaker and
acoustic-environment information concentrate in lower and middle layers
\citep{zhang2022mfaconformer,gong2023whisperat}; the softmax lets each family
choose at a cost of 13 parameters.

\paragraph{Token sequence.}
The trunk reads
\begin{multline}
  X_0 = \tau\,[\tok{BOS}, \tok{STEREO}, \tok{SEP}_1, \tok{ENR}_{1..K}, \\
  \tok{SEP}_2, \tok{AUD}_{1..T}, \tok{DEC}_{1..17}],
  \label{eq:seq}
\end{multline}
with $K=8$ enrollment tokens and $T=250$ audio tokens for 10\,s, i.e.\ 262 context
tokens and 279 tokens in all, each of width 512, scaled by a learned scalar $\tau$
initialized to $\sqrt{512}$ (\egtwo{}'s embedding scale). \tok{BOS} and the two
separators are learned vectors. $\tok{STEREO}=\LN(W\,h_s+b)$ is a projection of
the binaural-cue highway $h_s$ (\cref{sec:readouts}). The enrollment tokens are 8
learned queries that cross-attend (4 heads) to the enrollment's speaker mixture
$\mathbf{F}^{(s)}(x_e)$, so the sequence length does not depend on the
enrollment's duration. Audio tokens come in two variants: \textbf{\egl{}} (the
default) uses $\LN(W\mathbf{F}^{(q)}_t+b)$, a learned multi-layer interface;
\textbf{\egn{}} uses \egtwo{}'s pre-trained interface \cref{eq:native}, with
\texttt{embed\_audio} trained at the trunk learning rate. Decision tokens are
$\LN(\mathbf{d}_k)$ with $\mathbf{d}_k\in\R^{512}$ learned (8{,}704 parameters for
17 decisions).

\paragraph{The Jev mask.}
Let $\Ctx$ be the valid context positions, $\Enr\subset\Ctx$ the enrollment
positions, $\Dec$ the decision positions and $k_{\mathrm{VA}}$ the position of the
verification decision. Query $i$ may read key $j$ iff
\begin{equation}
  \begin{aligned}
  M_{ij}={}&[i=j]\vee\bigl(j\in\Ctx\wedge i\in\Ctx\cup\Dec\\
  &\wedge\neg[j\in\Enr\wedge i\notin\Enr\cup\{k_{\mathrm{VA}}\}]\\
  &\wedge\neg[i\in\Enr\wedge j\notin\Enr]\bigr),
  \end{aligned}
  \label{eq:mask}
\end{equation}
that is, the context reads the context, each decision token reads the context and
itself, only the verification decision reads the enrollment, and the enrollment
reads only itself. In every attention layer a forbidden logit is replaced by
$-2.4\cdot10^{38}$ before the softmax, so a forbidden key receives an attention
weight of exactly zero. Three kinds of context tokens can be masked: \tok{STEREO}
for mono clips, the enrollment tokens when there is no enrollment, and padded
audio frames (\cref{fig:overview}b).

\paragraph{Shared decision position.}
All decision tokens use one RoPE position right after the last \emph{valid} audio
token, $p(\tok{DEC}_k)=4+K+T_{\mathrm{valid}}$, while the context occupies
positions $0,\dots,3+K+T$. For a 10-s clip every decision token sits at position
262; for a 6-s clip in the same padded batch it sits at 162, so its distance to
the audio is the same as without padding. Per-slot positions after the padded
context would make outputs depend on the batch's padding and on the slot index.

\paragraph{Relation to Jev.}
Queries that read a context which never reads them back follow the
cross-attention pattern of encoder--decoder models \citep{vaswani2017attention}.
Compared with text questions after a causal audio context
\citep{qwenaudiojev2026}, \gj{} uses a bidirectional context, one learned token per
question, one shared decision position, and an isolated enrollment.

\subsection{Trunk}
\label{sec:trunk}

The trunk is \egtwo{}'s text backbone, loaded strictly from the public
checkpoint: 24 layers of width 512, gated-GELU feed-forward blocks of width 2048,
4 query heads, 2 key-value heads of size 256 on sliding layers and 1 of size 512
on global layers, and a PLE residual sub-block and a learned scalar per layer
(\cref{app:trunk}). The sliding window ($\pm512$ tokens) never binds for our
279-token sequences. Every operation except attention acts on each token
separately; in particular, the per-layer embedding of token $i$ depends only on
token $i$'s input. This is what lets the mask alone determine what each output
depends on (\cref{sec:guarantees}).

\subsection{Typed Readouts and the Speaker Branch}
\label{sec:readouts}

Let $\mathbf{z}_k\in\R^{512}$ be the final state of $\tok{DEC}_k$. Three
\emph{highway} features bypass the trunk: pooled statistics of the quality
mixture, a projection $h_a\in\R^{128}$ of a 40-dimensional position-free acoustic
descriptor (energy percentiles, band SNRs, spectral flatness, modulation), and
the binaural-cue highway, which is zero for mono clips (means and standard
deviations are over valid frames):
\begin{gather*}
  h_q=\silu\bigl(W\LN([\mathrm{mean}\,\mathbf{F}^{(q)};\mathrm{std}\,\mathbf{F}^{(q)}])\bigr)\in\R^{256},\\
  h_s=\silu(W_2(W_1\mathbf{v}+b_1)+b_2)\in\R^{256}.
\end{gather*}

\paragraph{\score{}} reads an ordinal quantity over anchors $c_1<\dots<c_M$: MOS
anchors $1.0,1.5,\dots,5.0$ ($M=9$) and SNR anchors $-10,-7.5,\dots,40$\,dB
($M=21$). For slot $k$ of family $f$,
\begin{gather}
  \mathbf{p}_k=\softmax\bigl(W_f\,\phi_f(\mathbf{z}_k+U_k\mathbf{g}_f)\bigr),
  \label{eq:score}\\
  \hat{y}_k=\textstyle\sum_m p_{k,m}c_m,\qquad
  \hat\sigma_k^2=\textstyle\sum_m p_{k,m}(c_m-\hat y_k)^2,\nonumber
\end{gather}
with $\phi_f(\mathbf{u})=\mathbf{x}+\silu(A_f\mathbf{x})$, $\mathbf{x}=\LN(\mathbf{u})$,
shared by the slots of a family, a per-slot context projection $U_k$, and highway
context $\mathbf{g}_f=[h_q;h_a;h_s]$ for \spatialmos{} and $[h_q;h_a]$ for
\monomos{} and SNR. The expectation is continuous in $(c_1,c_M)$. Trained against
histogram targets of width 0.4, the spread $\hat\sigma_k$ mostly reflects that
width, so we do not treat it as a calibrated uncertainty.

\paragraph{\noul{} and \choice{}.}
\noul{} reads a binary decision as the margin of two logits,
$\ell_k=o^+_k-o^-_k$ with $[o^+_k,o^-_k]=\mathrm{MLP}_k([\mathbf{z}_k;h_q;h_a])$, so
that $P(\text{yes})=\sigma(\ell_k)$. \choice{} reads
$P(c)=\softmax(\mathrm{MLP}_k([\mathbf{z}_k;h_q;h_a]))_c$. Each MLP is
LayerNorm$\to$Dense(256)$\to$SiLU$\to$Dense.

\paragraph{Speaker branch and verification.}
A TDNN frame network (a dense layer to 512 channels and two residual dilated
convolutions) runs on $\mathbf{F}^{(s)}$, followed by attentive statistics pooling
\citep{okabe2018attentive,desplanques2020ecapa} and a projection to an
L2-normalized embedding $\mathbf{e}\in\R^{256}$ (3.2M parameters; \cref{app:impl}).
The verification logit fuses a calibrated cosine with the VoiceAuth token's
margin,
\begin{equation}
  \ell_{\mathrm{VA}}=\alpha\cos(\mathbf{e}^{\mathrm{enr}},\mathbf{e}^{\mathrm{test}})
  +\beta+\gamma\,(o^+_{\mathrm{VA}}-o^-_{\mathrm{VA}}),
  \label{eq:va}
\end{equation}
with $[o^+_{\mathrm{VA}},o^-_{\mathrm{VA}}]$ a linear readout of
$\LN(\mathbf{z}_{\mathrm{VA}})$ and $\alpha,\beta,\gamma$ learned. In practice the
fused logit is almost exactly an affine function of the cosine ($r=0.9995$ on 461
trials of an earlier model), so open-set scoring uses the cosine alone, optionally with
adaptive score normalization (AS-Norm) \citep{matejka2017asnorm}. The speaker
branch does not pass through the trunk.

\subsection{Training}
\label{sec:training}

All losses are masked means, so a batch without labels for a head contributes
exactly zero:
\begin{multline}
  \mathcal{L}=\mathcal{L}^{\mathrm{Mono}}_{\score}+\mathcal{L}^{\mathrm{Sp}}_{\score}
  +\mathcal{L}^{\mathrm{VA}}_{\mathrm{BCE}}+\mathcal{L}_{\mathrm{AAM}}\\
  +\tfrac12\bigl(\mathcal{L}^{\mathrm{ND}}_{\mathrm{BCE}}+\mathcal{L}^{\mathrm{NC}}_{\mathrm{CE}}
  +\mathcal{L}^{\mathrm{SNR}}_{\score}\bigr).
  \label{eq:loss}
\end{multline}
The \score{} loss is a histogram (HL-Gauss) cross-entropy
\citep{imani2018distributional,farebrother2024stop} plus a Huber term on the
expectation; additive angular margin softmax \citep{deng2019arcface} trains the
speaker branch on auxiliary 3-s crops and on the verification pairs; noise type
uses label-smoothed cross-entropy (\cref{app:impl}). We use AdamW
\citep{loshchilov2019adamw} with three parameter groups (trunk $5\cdot10^{-5}$;
speaker branch $10^{-3}$, or $10^{-4}$ in the final stage of the curriculum;
everything else, including the decision tokens, $5\cdot10^{-4}$) and batches of 64
examples (16 per task family). The \textbf{single-stage} recipe trains all tasks
for 6k steps. The \textbf{curriculum} first trains verification pairs and noise
mixtures only for 10k steps (\texttt{pre}), then the speaker branch alone for 20k
steps (\texttt{speaker}), and finally runs the single-stage recipe initialized
from both (\texttt{joint}). It exists because tasks want different training
lengths: the small quality sets are learned in about 4k steps, while noise and
verification data are never exhausted. Fixed loss weights match adaptive
multi-task weighting when tuned \citep{kendall2018multitask,kurin2022unitary},
and staged training follows the motivation of linear probing before fine-tuning
\citep{kumar2022lpft}.

%% file: figures/overview.tex
\begin{tikzpicture}[
    font=\scriptsize,
    every node/.style={align=center},
    box/.style={draw, rounded corners=1.5pt, inner sep=1.5pt, line width=0.5pt,
                minimum height=0.62cm},
    inp/.style={box, fill=white, draw=black!70},
    frozen/.style={box, fill=frozenfill, draw=black!45},
    trained/.style={box, fill=trainfill, draw=trainline},
    eg/.style={box, fill=egfill, draw=egline},
    decb/.style={box, fill=decfill, draw=decline},
    spk/.style={box, fill=spkfill, draw=spkline},
    newb/.style={box, fill=newfill, draw=newred, line width=0.8pt},
    seq/.style={draw=white, line width=0.6pt, minimum height=0.42cm, inner sep=0pt,
                font=\scriptsize\bfseries},
    arr/.style={-{Stealth[length=2.6pt,width=2.4pt]}, line width=0.55pt, draw=black!60},
    sarr/.style={-{Stealth[length=2.6pt,width=2.4pt]}, line width=0.55pt, draw=spkline},
    narr/.style={-{Stealth[length=2.6pt,width=2.4pt]}, line width=0.7pt, draw=newred},
  ]

  \node[font=\small\bfseries, anchor=west] at (-0.05,6.05) {(a)};

  \node[inp, minimum width=1.9cm] (cues) at (1.28,5.50)
    {Binaural cues $\mathbf{v}$\\(8 cues, stereo only)};
  \node[inp, minimum width=2.05cm] (enr) at (3.575,5.50)
    {Enrollment $x_e$\\(optional, $\le$6\,s)};
  \node[inp, minimum width=3.0cm] (test) at (6.825,5.50)
    {Test clip $x$\\(10\,s, 16\,kHz, mid channel)};

  \node[frozen, minimum width=5.85cm] (conf) at (5.425,4.50)
    {Frozen Conformer = \egtwo{} audio tower (Gemma~4 E2B)\\
     13 taps $h^{(0)},\dots,h^{(12)}$ at 25\,Hz, for both clips};
  \node[spk, minimum width=1.9cm] (spkb) at (9.525,4.50)
    {Speaker branch\\TDNN + ASP $\to \mathbf{e}$};

  \node[trained, minimum width=2.0cm] (hs) at (1.40,3.50)
    {cue highway $h_s$\\$\to$ \tok{STEREO}};
  \node[trained, minimum width=2.05cm] (pool) at (3.575,3.50)
    {speaker mix $\mathbf{F}^{(s)}$\\$\to$ 8 queries};
  \node[trained, minimum width=3.0cm] (aud) at (6.825,3.50)
    {quality mix $\mathbf{F}^{(q)}$ $\to$ Dense + LN\\(\egn{}: \texttt{embed\_audio})};
  \node[decb, minimum width=1.9cm] (dtok) at (9.525,3.50)
    {learned tokens $\mathbf{d}_k$\\17 core + \textcolor{newred}{\textbf{1 added}}};

  \node[seq, fill=frozenfill, minimum width=0.75cm] (sBOS) at (0.375,2.62) {BOS};
  \node[seq, fill=ctxblue!70, minimum width=1.30cm] (sST) at (1.400,2.62) {STEREO};
  \node[seq, fill=frozenfill, minimum width=0.65cm] (sS1) at (2.375,2.62) {SEP};
  \node[seq, fill=enrpurple!70, minimum width=1.75cm] (sENR) at (3.575,2.62) {ENR $\times$ 8};
  \node[seq, fill=frozenfill, minimum width=0.65cm] (sS2) at (4.775,2.62) {SEP};
  \node[seq, fill=ctxblue!70, minimum width=3.45cm] (sAUD) at (6.825,2.62) {AUD $\times$ 250};
  \node[seq, fill=decfill, minimum width=1.50cm] (sDEC) at (9.300,2.62) {DEC $\times$ 17};
  \node[seq, fill=newfill, text=newred, minimum width=0.45cm] (sNEW) at (10.300,2.62) {+1};
  \node[font=\scriptsize, text=black!70, anchor=north] at (5.25,2.39)
    {262 context tokens + 17 core decision tokens + 1 added decision token, width 512};

  \node[eg, minimum width=10.5cm, minimum height=0.72cm] (trunk) at (5.25,1.50)
    {\textbf{\egtwo{} trunk}: 24 bidirectional layers, width 512, pretrained; frozen while a decision is added\\
     Jev mask: the context reads the context; each \tok{DEC} reads the context and itself;
     only \tok{DEC}$_{\mathrm{VA}}$ reads the enrollment};

  \node[trained, minimum width=1.85cm] (hMOS) at (0.925,0.42) {\score{} $\times$ 13\\MOS};
  \node[trained, minimum width=1.45cm] (hSNR) at (2.700,0.42) {\score{}\\SNR (dB)};
  \node[trained, minimum width=1.45cm] (hND) at (4.300,0.42) {\noul{}\\P(noise)};
  \node[trained, minimum width=1.50cm] (hNC) at (5.900,0.42) {\choice{}\\noise type};
  \node[newb, minimum width=1.60cm] (hSP) at (7.550,0.42)
    {\textcolor{newred}{\noul{} (added)}\\P(spoofed)};
  \node[spk, minimum width=2.20cm] (hVA) at (9.575,0.42)
    {\noul{} margin\\+ $\alpha\cos(\mathbf{e}_{\mathrm{enr}},\mathbf{e}_{\mathrm{test}})$};

  \draw[arr] (cues.south) -- (cues.south |- hs.north);
  \draw[arr] (enr.south) -- (enr.south |- conf.north);
  \draw[arr] (test.south) -- (test.south |- conf.north);
  \draw[arr] (pool.north |- conf.south) -- (pool.north);
  \draw[arr] (aud.north |- conf.south) -- (aud.north);
  \draw[sarr] (conf.east) -- (spkb.west);
  \draw[arr] (hs.south) -- (sST.north);
  \draw[arr] (pool.south) -- (sENR.north);
  \draw[arr] (aud.south) -- (sAUD.north);
  \draw[arr, draw=decline] (dtok.south) -- (dtok.south |- sDEC.north);
  \draw[arr] (0.375,2.40) -- (0.375,1.86);
  \draw[arr] (9.300,2.40) -- (9.300,1.86);
  \draw[narr] (10.300,2.40) -- (10.300,1.86);
  \foreach \h in {hMOS,hSNR,hND,hNC,hVA} {
    \draw[arr] (\h.north |- trunk.south) -- (\h.north);
  }
  \draw[narr] (hSP.north |- trunk.south) -- (hSP.north);
  \draw[sarr] (spkb.east) -- ++(0.45,0) |- (hVA.east);

  \begin{scope}[shift={(12.55,4.75)}]
    \pgfmathsetmacro{\cw}{0.27}
    \node[font=\small\bfseries, anchor=west] at (-1.45,1.30) {(b)};
    \fill[maskgray] (0,0) rectangle ({13*\cw},{-13*\cw});
    \fill[ctxblue] (0,0) rectangle ({9*\cw},{-9*\cw});
    \fill[maskgray] ({3*\cw},0) rectangle ({5*\cw},{-3*\cw});
    \fill[maskgray] ({3*\cw},{-5*\cw}) rectangle ({5*\cw},{-9*\cw});
    \fill[maskgray] (0,{-3*\cw}) rectangle ({3*\cw},{-5*\cw});
    \fill[maskgray] ({5*\cw},{-3*\cw}) rectangle ({9*\cw},{-5*\cw});
    \fill[enrpurple] ({3*\cw},{-3*\cw}) rectangle ({5*\cw},{-5*\cw});
    \fill[decgreen] (0,{-9*\cw}) rectangle ({3*\cw},{-13*\cw});
    \fill[decgreen] ({5*\cw},{-9*\cw}) rectangle ({9*\cw},{-13*\cw});
    \fill[enrpurple] ({3*\cw},{-10*\cw}) rectangle ({5*\cw},{-11*\cw});
    \foreach \k in {9,10,11,12} {
      \fill[selfgreen] ({\k*\cw},{-\k*\cw}) rectangle ({(\k+1)*\cw},{-(\k+1)*\cw});
    }
    \draw[white, line width=0.35pt, step=\cw] (0,{-13*\cw}) grid ({13*\cw},0);
    \draw[newred, line width=0.9pt] (0,{-12*\cw}) rectangle ({13*\cw},{-13*\cw});
    \draw[newred, line width=0.9pt] ({12*\cw},0) rectangle ({13*\cw},{-13*\cw});
    \foreach \lab [count=\i from 0] in {BOS,STEREO,SEP$_1$,ENR$_1$,ENR$_2$,SEP$_2$,AUD$_1$,AUD$_2$,AUD$_3$,DEC$_{\mathrm{MOS}}$,DEC$_{\mathrm{VA}}$,DEC$_{\mathrm{SNR}}$,DEC$_{\mathrm{spoof}}$} {
      \node[anchor=east, font=\scriptsize, inner sep=1pt] at (-0.03,{-(\i+0.5)*\cw}) {\lab};
      \node[anchor=west, font=\scriptsize, inner sep=1pt, rotate=90] at ({(\i+0.5)*\cw},0.03) {\lab};
    }
    \node[anchor=north, font=\scriptsize, text=black!70] at ({6.5*\cw},{-13*\cw-0.02}) {row = query, column = key};
  \end{scope}
  \begin{scope}[shift={(11.20,0.70)}]
    \foreach \col/\txt/\x/\y in {ctxblue/context reads context/0/0,
                                 enrpurple/enrollment: ENR{,} DEC$_{\mathrm{VA}}$/0/-0.31,
                                 decgreen/decision reads context/0/-0.62,
                                 selfgreen/decision reads itself/2.95/0,
                                 maskgray/masked (weight 0)/2.95/-0.31} {
      \fill[\col, draw=black!30, line width=0.2pt] (\x,\y) rectangle ++(0.2,0.18);
      \node[anchor=west, font=\scriptsize, inner sep=1pt] at ({\x+0.24},{\y+0.09}) {\txt};
    }
    \draw[newred, line width=0.9pt] (2.95,-0.62) rectangle ++(0.2,0.18);
    \node[anchor=west, font=\scriptsize, inner sep=1pt] at (3.19,-0.53) {added decision};
  \end{scope}
\end{tikzpicture}

%% file: sections/04_guarantees.tex
\section{Exact Non-Interference and Extensibility}
\label{sec:guarantees}

\subsection{Guarantees}
\label{sec:props}

Write the trunk as $L$ layers, each a composition of \emph{token-wise} maps
(norms, feed-forward block, PLE sub-block, layer scalar), where the map applied
to token $i$ depends only on token $i$'s state and its per-layer input, and one
masked attention $y_i=\sum_j a_{ij}v_j$ with $a_{ij}=0$ whenever $M_{ij}$ is false.
Proofs are in \cref{app:proofs}.

\begin{proposition}[Context invariance]
\label{prop:context}
For every layer and every $i\in\Ctx$, the state $h^{(\ell)}_i$ is a function of the
valid context inputs and their positions only; it does not depend on which
decision tokens are present, on their embeddings, or on their order.
\end{proposition}

\begin{proposition}[Slot independence]
\label{prop:slot}
The final state $\mathbf{z}_k$ of a decision token is a function of the valid
context, of its own input token and of the shared position only; it does not
depend on any other decision token, nor on how many there are.
\end{proposition}

\begin{proposition}[Enrollment isolation]
\label{prop:enroll}
Every output except VoiceAuth is independent of the enrollment's content and of
its presence.
\end{proposition}

\begin{proposition}[Padding invariance, permutation equivariance]
\label{prop:pad}
With the shared position $4+K+T_{\mathrm{valid}}$, every output is the same
whether or not the audio is padded; permuting the decision tokens permutes their
outputs and changes nothing else.
\end{proposition}

\begin{proposition}[Private capacity]
\label{prop:private}
Parameters whose only path to the outputs runs through a new decision token's
stream or its readout preserve every existing output; for example a low-rank
delta on the trunk weights applied at that token's position, or a layer mixture
and pooled highway over the frozen encoder that feed only the new head.
\end{proposition}

\begin{corollary}[Zero-regression task addition]
\label{cor:add}
Let a trained model have shared parameters $\theta$ (adapters, layer mixtures,
trunk, special tokens, highways) and per-decision parameters $(\mathbf{d}_k,\psi_k)$,
with $\psi_k$ the readout of decision $k$. Add a decision $k^\star$ with a new token
$\mathbf{d}_{k^\star}$, readout $\psi_{k^\star}$ and private parameters $\pi_{k^\star}$
(\cref{prop:private}), and train only $(\mathbf{d}_{k^\star},\psi_{k^\star},\pi_{k^\star})$.
Then every existing output is unchanged, exactly and for every input, and a loss
on $k^\star$ has zero gradient with respect to every other decision's token and
readout.
\end{corollary}

\begin{corollary}[Subsets, caching and late questions]
\label{cor:subset}
Any subset of decisions can be evaluated by including only their tokens, with
outputs identical to the full pass. Since the context never reads decision tokens,
its keys and values can be cached (24 layers $\times$ 262 tokens $\times$ 1{,}024
values, about 12.9\,MB in bfloat16 for a 10-s clip), and a decision asked later
about the same clip costs one token.
\end{corollary}

\cref{cor:add} requires private readouts or frozen shared ones: one \score{} head
serves all 9 spatial slots, so a tenth spatial dimension needs its own head or
must train only its token through the frozen family head. A new head may
\emph{read} shared features (for example $h_a$) without breaking the guarantee, as
long as it does not update them. Any operation that mixes tokens or examples
outside attention (batch normalization, pooling over decision tokens,
capacity-limited expert routing) would break the guarantees; \gj{} has none.

\subsection{Verification at Full Scale}
\label{sec:verify}

The propositions hold in exact arithmetic. We check them on the full-size
\egtwo{} trunk with its public weights (float64 NumPy transcription of the
reference implementation) on 262 random unit-RMS context tokens and 17 random
decision tokens at the shared position, against two masks that lack the
guarantees: decision tokens that attend to each other (as DETR's and the
Q-Former's queries do), and a fully bidirectional mask (as with several
\texttt{[CLS]} tokens). Final decision states have norm 27.3 on average.

\begin{table}[t]
  \caption{Guarantees measured on the full-size \egtwo{} trunk (public weights,
  float64). Max $|\Delta|$: largest absolute change of any coordinate of the
  compared states; relative: $\|\Delta\|/\|\mathbf{z}\|$. Alternatives: Q~=
  decision tokens attend to each other; B~= fully bidirectional; P~= per-slot
  positions after the padded context.}
  \label{tab:guarantees}
  \centering
  \begin{small}
  \setlength{\tabcolsep}{2.5pt}
  \begin{tabular}{@{}lll@{}}
    \toprule
    Operation (outputs compared) & Jev mask & Alternative \\
    \midrule
    Append a decision (17 outputs) & $1.3\cdot10^{-12}$ & Q 0.38, B 0.76 \\
    \quad (context, all layers) & $3.4\cdot10^{-12}$ & B 0.84 \\
    SNR decision alone & $4.1\cdot10^{-13}$ & Q 0.61, B 0.83 \\
    Reverse decision order & $3.2\cdot10^{-13}$ & -- \\
    Other enrollment (16 outputs) & 0 (bit-identical) & -- \\
    No enrollment (16 outputs) & 0 (bit-identical) & -- \\
    Pad 8\,s to 10\,s (17 outputs) & $3.0\cdot10^{-12}$ & P 1.14 \\
    \bottomrule
  \end{tabular}
  \end{small}
\end{table}

Under the Jev mask every guarantee holds to float64 round-off, for the outputs and
for the context at every layer (\cref{tab:guarantees}). Differences of order
$10^{-12}$ appear only when the number of tokens changes, which changes the order
of floating-point sums; when the shapes stay the same, the outputs are
bit-identical. When decision tokens may attend to each other, adding one decision
changes each of the others by 18\% to 177\% (38\% overall); with a fully
bidirectional mask, adding a decision also changes the audio context by 84\%. The
decision tokens here are random, so the size of these changes is illustrative;
that they are non-zero is not. In float32 the same operations move the outputs by
at most $1.4\cdot10^{-5}$ relative (\cref{app:numerics}).

\subsection{Adding a Decision}
\label{sec:protocols}

Three protocols add a decision $k^\star$ to a trained model. \textbf{P1}
(frozen-base add-on) trains only $\mathbf{d}_{k^\star}$ (512 parameters) and a new
readout; existing outputs are unchanged exactly (\cref{cor:add}) and the data need
labels for the new task only. \textbf{P2} (private capacity) also trains
parameters that act only on the new decision (\cref{prop:private}), with the same
guarantee. \textbf{P3} (joint fine-tuning) fine-tunes everything on all tasks;
every output changes, old data must be replayed and every task re-validated.
\Cref{sec:addon} runs P2 and P3 on a trained model.

A new decision costs one more token through 24 layers: about 136M
multiply-accumulates for the weights and 15M for attention, about 0.30\,GFLOP or
0.13\% of the $\approx$234\,GFLOP of a full pass. In parameters it costs 512 for the
token plus about 0.23M for a \noul{} or \choice{} head, about 0.6M for a \score{}
head with its own context projection, or nothing more if a frozen family head is
reused. \Cref{tab:interfaces} compares this with other ways of adding a task.

\begin{table}[t]
  \caption{Adding one decision under different interfaces.}
  \label{tab:interfaces}
  \centering
  \begin{small}
  \setlength{\tabcolsep}{2.5pt}
  \begin{tabular}{@{}lccc@{}}
    \toprule
    Interface & \begin{tabular}[c]{@{}c@{}}Extra\\cost\end{tabular} &
    \begin{tabular}[c]{@{}c@{}}Others\\unchanged\end{tabular} &
    \begin{tabular}[c]{@{}c@{}}Attention\\over time\end{tabular} \\
    \midrule
    New specialist model & model & yes & yes \\
    Pooled features + head & head & yes & no \\
    Attention-pooling head & head & yes & shallow \\
    Audio LLM, text answers & decoding & no & yes \\
    Queries see each other & token & no & yes \\
    \textbf{\gj{}, P1/P2} & \textbf{token} & \textbf{exactly} & \textbf{24 layers} \\
    \gj{}, P3 & token & no & 24 layers \\
    \bottomrule
  \end{tabular}
  \end{small}
\end{table}

%% file: sections/05_experiments.tex
\section{Experiments}
\label{sec:experiments}

\begin{table*}[t]
  \caption{Test results of \gjeg{} (\egl{}, curriculum). Spatial and Mono: mean
  per-dimension PCC; AP: all-pairs cosine scoring on 495 held-out speakers; V1O:
  VoxCeleb1-O; SNR: MAE on noisy clips. Bold: our model on speaker- and
  source-disjoint splits. Second row: the same recipe on the splits of an earlier
  version of this work, whose \monomos{} test set leaked ($^\dagger$;
  \cref{app:corrections}).}
  \label{tab:main}
  \centering
  \begin{small}
  \setlength{\tabcolsep}{5pt}
  \newcommand{\hd}[1]{\begin{tabular}[b]{@{}c@{}}#1\end{tabular}}
  \begin{tabular}{@{}lcccccccccc@{}}
    \toprule
    Splits & \hd{Spatial\\(9)} & \hd{Mono\\(4)} & \hd{Mono\\ext.} & \hd{AP\\EER\%} &
    \hd{AP TPR\\@$10^{-4}$\%} & \hd{V1O\\EER\%} & \hd{V1O\\minDCF} & \hd{Noise\\det.\%} &
    \hd{Noise\\type\%} & \hd{SNR\\MAE (dB)} \\
    \midrule
    \textbf{Speaker/source-disjoint} & \textbf{0.770} & \textbf{0.864} & \textbf{0.738} &
      \textbf{2.90} & \textbf{70.6} & \textbf{1.85} & \textbf{0.292} & \textbf{99.28} &
      \textbf{87.5} & \textbf{1.14} \\
    Earlier version & 0.760 & 0.827$^\dagger$ & 0.738 & 2.90 & 70.6 & 1.83 & 0.295 & 99.28 & 88.5 & 1.11 \\
    \bottomrule
  \end{tabular}
  \end{small}
\end{table*}

\subsection{Setup}
\label{sec:setup}

\paragraph{Data and splits.} \Cref{tab:data} summarizes the data; details are in
\cref{app:data}. \spatialmos{} has 9 perceptual ratings (overall, noise, speech
and excitation quality, loudness, localization, stability, artifacts and noise
behaviour) of 10{,}432 pristine stereo clips from 10 rating campaigns, split by
source group with cross-campaign aliases merged. \monomos{} pools 11 mono
sources with 4 ratings, split by the underlying speaker, participant or source,
plus an external set used only for validation and test (``Mono ext.'').
Verification uses VoxCeleb2 \citep{chung2018voxceleb2}, with 20\% of the speakers
held out entirely for validation and test, and VoxCeleb1-O (cleaned)
\citep{nagrani2017voxceleb}. Noise examples mix read speech with real recordings
of 6 noise classes, re-paired for every example, at an SNR uniform in
$[-5,30]$\,dB relative to the active speech level; 20\% are clean (detection
target 0, type masked, SNR target 37.5\,dB), and near-silent noise recordings are
excluded.

\begin{table}[t]
  \caption{Data and splits. Groups (speakers, participants, source recordings)
  are disjoint across splits; \monomos{} includes the external set (355
  validation and 351 test clips).}
  \label{tab:data}
  \centering
  \begin{small}
  \setlength{\tabcolsep}{2pt}
  \begin{tabular}{@{}lrrrl@{}}
    \toprule
    Task & Train & Val & Test & Split by \\
    \midrule
    \spatialmos{} & 8{,}285 & 920 & 1{,}227 & source group \\
    \monomos{} & 21{,}722 & 1{,}491 & 3{,}308 & speaker/source \\
    VoxCeleb2 (VA) & 4{,}795 spk. & 2{,}048 & 4{,}096 & speaker \\
    VoxCeleb1-O & -- & -- & 37{,}611 & disjoint set \\
    Noise det./type/SNR & 12k speech & 1{,}536 & 3{,}072 & recording \\
    \bottomrule
  \end{tabular}
  \end{small}
\end{table}

\paragraph{Metrics.} Quality: per-dimension Pearson correlation (PCC), averaged
over dimensions (never pooled). Verification: EER and minDCF
($P_{\mathrm{tar}}=0.01$) on VoxCeleb1-O (first 10\,s of each utterance), and EER
and true-positive rate (TPR) at a false-acceptance rate of $10^{-4}$ on all pairs
of 495 held-out speakers (25{,}016 genuine and 8.36M impostor pairs). Noise:
detection accuracy, 6-class accuracy and SNR mean absolute error (MAE) on noisy
clips.

\paragraph{Protocol and runs.} Recipe decisions are made on validation curves;
the reported model is the last checkpoint and each test set is evaluated once, on
one TPU v5e chip in JAX/Flax. The headline model is \egl{} with the curriculum
(its \texttt{pre} and \texttt{speaker} stages, which see no quality data, are
shared with an earlier version). The design comparisons of \cref{sec:ablations}
were run on the earlier splits and are reported without \monomos{}. A same-seed
replicate moves noise-type accuracy by up to 3.3 points but the SNR error by only
0.01\,dB (\cref{app:stats}).

\subsection{Main Results}
\label{sec:main}

\Cref{tab:main} shows the test results. \textbf{Quality}: 0.770 Spatial and 0.864
Mono PCC, and 0.738 on the 351 external clips. \textbf{Verification}: VoxCeleb1-O
EER 1.85\% (1.74\% with AS-Norm) and all-pairs TPR 70.6\% at $10^{-4}$.
\textbf{Noise}: 99.3\% detection, 87.5\% noise-type accuracy and 1.14\,dB SNR error;
99.0\% of clean clips are placed at or above 30\,dB. The spatial-specific
stability, artifacts and noise-behaviour dimensions are the hardest (0.67--0.73),
and stationary noise is the weakest class (60\%; \cref{app:results}). The same
recipe on the earlier splits gives nearly the same numbers. Pooled \monomos{} is
the exception (0.827), but it is measured on a different test set, which leaked
and was 76\% one directory of 30 speakers; the external set, identical in both
versions, gives 0.738 in both (\cref{app:repro}).

\subsection{What the Design Choices Contribute}
\label{sec:ablations}

\begin{table}[t]
  \caption{Design choices on the earlier splits (test; \monomos{} omitted).
  Interfaces and recipes: means over two seeds; controls: single-stage recipe,
  seed 42.}
  \label{tab:ablations}
  \centering
  \begin{small}
  \setlength{\tabcolsep}{2.4pt}
  \begin{tabular}{@{}lccccc@{}}
    \toprule
    Model & Spatial & \begin{tabular}[c]{@{}c@{}}V1O\\EER\%\end{tabular} &
    \begin{tabular}[c]{@{}c@{}}Noise\\det.\%\end{tabular} &
    \begin{tabular}[c]{@{}c@{}}Noise\\type\%\end{tabular} &
    \begin{tabular}[c]{@{}c@{}}SNR\\(dB)\end{tabular} \\
    \midrule
    \egl{}, curriculum & 0.756 & 1.86 & 99.04 & 89.1 & 1.07 \\
    \egn{}, curriculum & 0.716 & 1.85 & 99.07 & 87.9 & 1.04 \\
    \egl{}, single-stage & 0.758 & 3.03 & 99.12 & 84.4 & 1.07 \\
    \egn{}, single-stage & 0.713 & 2.98 & 98.62 & 82.7 & 1.29 \\
    \midrule
    Trunk pretrained, tuned & 0.759 & 3.02 & 99.19 & 83.7 & 1.06 \\
    Trunk random init & 0.760 & 3.00 & 98.80 & 81.5 & 1.26 \\
    Trunk pretrained, frozen & 0.758 & 3.16 & 98.73 & 82.3 & 1.32 \\
    No trunk & 0.762 & 2.99 & 98.57 & 79.9 & 1.38 \\
    \bottomrule
  \end{tabular}
  \end{small}
\end{table}

\paragraph{Learned multi-layer tokens versus \egtwo{}'s native tokens.} \egn{}
feeds the trunk exactly the audio tokens \egtwo{} was pre-trained on, and it is
consistently worse on spatial quality ($-0.04$ PCC under both recipes;
\cref{tab:ablations}). The losses are largest on low-level acoustic dimensions
(artifacts, noise behaviour, speech quality and stability, $-0.06$ to $-0.08$),
and \egn{}'s validation Spatial PCC \emph{falls} during training (0.771 to 0.738
in the joint stage). The native interface projects only the Conformer's last
layer into \egtwo{}'s semantic space, trained for retrieval of content and sound
events, while quality and noise depend on lower and middle layers. When hosting
decisions on an embedding model, reading the encoder's intermediate layers works
better than reading its embedding-space projection.

\paragraph{What the trunk and its pre-training contribute.} \textbf{The trunk is
needed for SNR and noise type, not for quality}: without it (decision states
become the learned tokens and heads read only the pooled highways) the SNR error
rises by 0.31\,dB against the two-seed mean and noise-type accuracy falls by 4.5
points, while Spatial PCC barely moves. Decisions whose evidence is localized in
time need the trunk. \textbf{\egtwo{} needs its pre-training}: from random
initialization the trunk keeps only part of the benefit (1.26\,dB, between 1.06
pretrained and 1.38 without a trunk). \textbf{A frozen \egtwo{} trunk keeps quality
and verification}: Spatial PCC is unchanged and VoxCeleb1-O EER (3.16\%) equals
that of a same-seed replicate of the fine-tuned run, while SNR degrades by
0.26\,dB; this is the basis of on-device sharing and of the add-on protocols.
Verification does not depend on the trunk, consistent with the speaker branch
bypassing it.

\paragraph{Recipes.} The curriculum's gains come from the shared speaker stage
(VoxCeleb1-O EER $-1.17$ points for \egl{}, $-1.13$ for \egn{}) and from noise type
($+4.7$ and $+5.2$ points); the SNR error does not improve, because the
\texttt{pre} stage under-fits the noise tasks at an untuned trunk learning rate
(\cref{app:results}).

\subsection{Verification in Context and Cost}
\label{sec:cost}

On VoxCeleb1-O (first 10\,s of each utterance), \gj{}'s cosine verifier reaches
1.85\% EER (1.74\% with AS-Norm), about 1.7--2$\times$ the EER of ECAPA-TDNN
(0.87--1.01\%) and far below the 6.50\% reported for typed readouts in an audio LLM
\citep{qwenaudiojev2026}, from a 3.2M-parameter branch over frozen, ASR-oriented
features (\cref{app:results}). The model has $\approx$452M parameters (303M
Conformer, 136M trunk, 11.2M \gj{}-specific, 1.5M speaker class centres) and costs
$\approx$234\,GFLOP per 10-s clip, computed rather than measured
(\cref{app:cost}).

%% file: sections/06_addon.tex
\section{Adding a Decision After Training}
\label{sec:addon}

We now add to the trained model of \cref{sec:experiments} a decision it was
never trained for: whether the speech in a clip is spoofed or synthetic, a
question that cheap voice cloning has made pressing for voice authentication.

\paragraph{The added decision} has its own token, its own layer mixture over the
13 Conformer taps (spoofing cues need not live where quality or speaker cues do),
a pooled highway $h_t$ over that mixture, and a private \noul{} head that reads
$[\mathbf{z}_t;h_t;h_a]$: 761{,}103 parameters (protocol P2) and 0.13\% of a pass
(\cref{fig:overview}, red; \cref{app:impl}).

\paragraph{Data and training.} ASVspoof~5 track~1 \citep{wang2024asvspoof5}
supplies 182{,}357 training utterances (attacks A01--A08) and balanced subsets of
4{,}096 development (A09--A16) and 16{,}384 evaluation utterances (A17--A32, 74.5\%
through codecs unseen in training), with disjoint speakers (\cref{app:data}). The
add-on freezes every existing parameter and trains only the new ones (4k steps);
joint training (P3) adds spoofing as a fifth task family and trains everything.

\begin{table}[t]
  \caption{Adding spoofed-speech detection: test metrics of existing decisions
  and of the new one (ASVspoof~5 evaluation subset).}
  \label{tab:addon}
  \centering
  \begin{small}
  \setlength{\tabcolsep}{2.2pt}
  \begin{tabular}{@{}lcccccc@{}}
    \toprule
    & Spatial & \begin{tabular}[c]{@{}c@{}}Mono\\ext.\end{tabular} &
    \begin{tabular}[c]{@{}c@{}}V1O\\EER\%\end{tabular} &
    \begin{tabular}[c]{@{}c@{}}Noise\\type\%\end{tabular} &
    \begin{tabular}[c]{@{}c@{}}SNR\\(dB)\end{tabular} &
    \begin{tabular}[c]{@{}c@{}}Spoof\\EER\%\end{tabular} \\
    \midrule
    Model (\cref{tab:main}) & 0.770 & 0.738 & 1.85 & 87.5 & 1.14 & -- \\
    + spoofing, add-on & 0.770 & 0.738 & 1.85 & 87.5 & 1.14 & \textbf{13.9} \\
    + spoofing, joint & 0.770 & 0.731 & 1.81 & 85.7 & 1.18 & 16.6 \\
    \bottomrule
  \end{tabular}
  \end{small}
\end{table}

\paragraph{The existing decisions do not change.} Every existing parameter
receives zero updates (a unit test compares them with their loaded values after
add-on training). We also ran the model and the add-on model through the released
inference tool on 152 real recordings, 120 binaural clips with spatial jitter, DSP
glitches, real noise, coloration or gated noise and 32 ASVspoof~5 utterances: all
2{,}904 output values of the 16 decisions that need no enrollment are
bit-identical, so every test metric of the existing decisions is unchanged
(\cref{tab:addon}). Joint training moves them: noise-type accuracy falls by 1.8
points (per-class swings up to 21 points), external \monomos{} PCC by 0.006, and the
SNR error rises by 0.04\,dB. With one run each we cannot separate the added task
from run-to-run variation, and that is the point: after joint training every
shipped decision must be re-validated; after the add-on none can have changed.

\paragraph{The new decision works.} The add-on reaches 13.9\% EER (AUC 0.931) on
the evaluation subset, and five add-ons to the model trained on the earlier
splits reach 14.0--15.0\% (\cref{app:results}). Joint training is worse on the new
task too (16.6\%), although both reach 2.6--3.7\% on the development set, which has
no codecs. The challenge's RawNet2 and AASIST baselines, trained from scratch,
exceed 29\%; stronger systems use self-supervised front ends and codec
augmentation, which our head does not. On the 120 genuine binaural recordings the
add-on's largest spoofing probability is $6\cdot10^{-8}$.

%% file: sections/07_discussion.tex
\section{Discussion and Limitations}
\label{sec:discussion}

\paragraph{When to use it.} \gjeg{} fits a product that needs several decisions
per clip, some depending on where in time the evidence lies, and that wants to add
decisions later without re-validating the ones it ships.

\paragraph{Limitations.}
(i) \emph{Statistics}: the headline model is a single run, the design
comparisons come from the earlier splits, and intervals ignore speaker and
source-group clustering. (ii) \emph{No attention-pooling baseline}: per-task
attention heads over frozen frames are also additive and attend over time, but
read fixed features in one or two layers. (iii) \emph{Verification} rests on the
separate speaker branch; the VoiceAuth token adds almost nothing to \cref{eq:va}.
(iv) \emph{The added decision} is far from the best spoofing detectors (no codec
augmentation, one corpus, balanced subsets), and the real-audio check omits
verification. (v) \emph{Data}: the noise test set is synthetic, VoxCeleb1-O is
scored on its first 10\,s, and compute was computed, not measured.

\paragraph{Conclusion.} \gjeg{} answers 17 audio questions in one pass of
EmbeddingGemma~2. Its decision mask makes every decision exactly independent of
every other, so a decision added on frozen weights cannot move any output already
shipped, as adding spoofed-speech detection confirms.

%% file: sections/appendix.tex

\FloatBarrier
\section{Proofs}
\label{app:proofs}

We use the notation of \cref{sec:props}. Each trunk layer $\ell$ maps states
$h^{(\ell)}=(h^{(\ell)}_i)_i$ to $h^{(\ell+1)}$ through token-wise maps and one masked
attention. A token-wise map applied to token $i$ depends only on $h^{(\ell)}_i$, on
the per-layer input $P_{\ell,i}$ and on parameters; by \cref{eq:ple},
$P_{\ell,i}$ depends only on the input embedding of token $i$. The masked
attention computes $y_i=\sum_j a_{ij}v_j$ with
$a_{ij}=\exp(\tilde s_{ij})/\sum_{j'}\exp(\tilde s_{ij'})$, where
$\tilde s_{ij}=q_i^{\top}k_j$ if $(i,j)$ is allowed by \cref{eq:mask} and
$-2.4\cdot10^{38}$ otherwise; the exponential of a forbidden logit underflows to
zero, so $a_{ij}=0$ exactly for forbidden $j$, and the allowed weights still sum
to one. Every row allows at least its diagonal. Queries, keys and values of token
$j$ are token-wise functions of $h^{(\ell)}_j$ and of the position $p_j$ (RoPE).

\paragraph{Proof of \cref{prop:context}.} By induction on $\ell$. At $\ell=0$,
$h^{(0)}_i$ is the input of token $i$. Assume the claim for layer $\ell$. For
$i\in\Ctx$, row $i$ allows only keys $j\in\Ctx$, so $y_i$ is a function of
$\{(h^{(\ell)}_j,p_j)\}_{j\in\Ctx}$, which by the hypothesis are functions of the
valid context inputs and positions only. The token-wise maps preserve this.
Decision tokens never appear as keys in a context row, so their number,
embeddings and order do not enter. \qed

\paragraph{Proof of \cref{prop:slot}.} Row $k\in\Dec$ allows only keys in $\Ctx$
(minus $\Enr$ unless $k=k_{\mathrm{VA}}$) and key $k$ itself. The context states are
invariant by \cref{prop:context}; the state of token $k$ is computed from its own
input $\LN(\mathbf{d}_k)$ and its position, by induction with the same argument.
No other decision token is an allowed key of row $k$, so $\mathbf{z}_k$ does not
depend on them or on their number. \qed

\paragraph{Proof of \cref{prop:enroll}.} Enrollment rows allow only enrollment
keys, so by induction every enrollment state is a function of the enrollment
inputs only. Enrollment columns are allowed only in enrollment rows and in the
VoiceAuth row. Repeating the induction of \cref{prop:context} on $\Ctx\setminus\Enr$
shows that every non-enrollment context state is a function of the
non-enrollment context only, and so (by \cref{prop:slot}) is every decision state
other than VoiceAuth's. The heads read decision states and highway features, and
neither depends on the enrollment; the speaker branch's enrollment embedding
enters only the verification logit. \qed

\paragraph{Proof of \cref{prop:pad}.} (a) Padded frames are masked as keys for
every valid row, valid tokens keep their positions, and the decision position
depends only on $T_{\mathrm{valid}}$; the highways and layer-mixture statistics
use masked means. Hence every valid state and every output is the same with and
without padding. (b) All decision tokens share one position and the decision
block of the mask is the identity, so the computation of decision token $k$ does
not depend on its index; permuting the decision tokens permutes their states. \qed

\paragraph{Proof of \cref{prop:private}.} A parameter whose only path to the
outputs runs through the new token's stream changes only the new token's states,
and no other row allows the new token as a key, so no other state reads them. A
parameter whose only path runs through the new readout (a private layer mixture
and highway computed from the frozen encoder taps and read only by the new head)
changes only the new output. \qed

\paragraph{Proof of \cref{cor:add,cor:subset}.} With $\theta$ and the existing
$(\mathbf{d}_k,\psi_k)$ fixed, the context states are unchanged by
\cref{prop:context} and the existing decision states by \cref{prop:slot}; their
readouts are unchanged by construction, and by \cref{prop:private} the private
parameters $\pi_{k^\star}$ reach no existing output. The loss on $k^\star$ is a
function of $(\theta,\mathbf{d}_{k^\star},\psi_{k^\star},\pi_{k^\star})$ and of the context
only, so its gradient with respect to $(\mathbf{d}_k,\psi_k)$, $k\ne k^\star$, is
zero. \Cref{cor:subset} follows from the first two propositions, and caching is
valid because the context states, and hence their keys and values, do not depend
on the decision tokens. \qed

\FloatBarrier
\section{The EG2 Trunk and Port Verification}
\label{app:trunk}

\paragraph{Layer equations.} Let $X_0\in\R^{L\times512}$ be the token sequence
\cref{eq:seq} and $\RMS_{\gamma}(x)=x/\sqrt{\mathrm{mean}(x^2)+10^{-6}}\odot\gamma$
($\RMS$ without $\gamma$ has no learned scale). \egtwo{} first computes the
projection-only per-layer embeddings
\begin{equation}
  P=\RMS_{\gamma_p}\bigl(\mathrm{reshape}(X_0W_p/\sqrt{512},\,[L,24,512])\bigr).
  \label{eq:ple}
\end{equation}
Layer $\ell$ ($\ell=0,\dots,23$; global iff $\ell\bmod 6=5$) maps $x\mapsto x'$:
\begin{align}
  h&=\RMS_{\gamma_1}(x),\quad q_n=\mathrm{RoPE}(\RMS_{\gamma_q}(hW^q_n)),\quad
     k_g=\mathrm{RoPE}(\RMS_{\gamma_k}(hW^k_g)),\quad v_g=\RMS(hW^v_g),\\
  y&=x+\RMS_{\gamma_2}\Bigl(\bigl[\softmax(q_nk_{g(n)}^{\top}+\bar M)\,v_{g(n)}\bigr]_{n=1..4}W^o\Bigr),\\
  z&=y+\RMS_{\gamma_4}\bigl(W^d(\gelu(W^g\tilde y)\odot W^u\tilde y)\bigr),\qquad \tilde y=\RMS_{\gamma_3}(y),\\
  x'&=s_\ell\Bigl(z+\RMS_{\gamma_5}\bigl(W^{pp}(\gelu(zW^{pg})\odot P_\ell)\bigr)\Bigr).
\end{align}
$\bar M$ is the additive form of the Jev mask (0 or $-2.4\cdot10^{38}$). The trunk
output is $\RMS_{\gamma_f}(x_{24})$. There is no $1/\sqrt{d_h}$ logit scaling (it is
folded into the QK-norm scales) and no soft-cap. On sliding layers query head $n$
shares key-value head $g(n)=\lfloor n/2\rfloor$ (2 key-value heads of size 256);
global layers have one key-value head of size 512. $s_\ell$ is a learned per-layer
scalar (0.12 to 0.97 in the release). RoPE uses base $10^4$ on sliding and $10^6$
on global layers with full rotation. Every operation except attention acts on each
token separately.

\paragraph{Release, strict loader and port verification.}
\label{app:port}
We use the Hugging Face release \texttt{google/embeddinggemma-2} (Apache~2.0). The
loader reads only the text-model tensors and maps the PyTorch layouts to the
einsum layouts of the Gemma~4 blocks of the \texttt{gemma} JAX library. Every
trunk parameter must be found with the right shape and every text tensor must be
used, except the token-embedding table and the $512\to768$ output projection:
136{,}391{,}704 of 136{,}391{,}704 trunk parameters are loaded. \Cref{tab:port}
lists the checks.

\begin{table}[ht]
  \caption{Port verification.}
  \label{tab:port}
  \centering
  \begin{small}
  \begin{tabular}{@{}L{0.62\linewidth}L{0.33\linewidth}@{}}
    \toprule
    Check & Result \\
    \midrule
    Tiny random \egtwo{} (one 5:1 period, grouped-query attention, sliding window
      exercised, shared decision positions) against a line-by-line NumPy
      transcription of the reference model & max error $<2\cdot10^{-4}$ \\
    Full size, real weights: JAX in float32 against the NumPy transcription in
      float64; random unit-RMS inputs with padding and 17 shared positions &
      relative L2 error $2.1\cdot10^{-4}$; min.\ per-token cosine 1.000000 \\
    End-to-end text retrieval: 5 queries $\times$ 5 documents with the documented
      task prefixes; mean pool $\to$ 768 $\to$ L2 & top-1 retrieval 5/5 \\
    Audio-tower identity against the Gemma~4 E2B audio encoder & 271/271 non-scalar
      tensors (304{,}824{,}608 values) bit-identical \\
    \bottomrule
  \end{tabular}
  \end{small}
\end{table}

\FloatBarrier
\section{Implementation Details}
\label{app:impl}

\paragraph{Highways and binaural cues.} $h_q$ is computed from the masked mean and
standard deviation of $\mathbf{F}^{(q)}$ over valid frames, followed by LayerNorm,
a dense layer to 256 and SiLU. $h_a=\silu(W_2(W_1\mathbf{a}+b_1)+b_2)$ with
$\mathbf{a}\in\R^{40}$ the acoustic descriptor and $W_1,W_2$ of width 128.
$h_s=\silu(W_2(W_1\mathbf{v}+b_1)+b_2)$ with $W_1\in\R^{64\times8}$ and
$W_2\in\R^{256\times64}$ for stereo clips and $h_s=0$ for mono clips, whose
\tok{STEREO} token is also masked. Head dropout 0.1 is applied to the decision
states and the highways before the heads.

\paragraph{Speaker branch.} $\mathbf{F}^{(s)}$ passes through a dense layer to 512
channels, LayerNorm and SiLU, then two residual blocks
$g\leftarrow g+\silu(\LN(\mathrm{conv}(g)))$ with kernel 5 and with kernel 3 and
dilation 2. Attentive statistics pooling computes, for each channel $c$,
\begin{equation}
  w_{t,c}=\softmax_t\bigl(\mathbf{v}_c^{\top}\tanh(\mathbf{A}[\mathbf{g}_t;\bar{\mathbf{g}};\mathbf{s}_g])\bigr),\qquad
  \mu_c=\textstyle\sum_t w_{t,c}g_{t,c},\qquad
  \sigma_c=\sqrt{\textstyle\sum_t w_{t,c}g_{t,c}^2-\mu_c^2},
\end{equation}
with $\bar{\mathbf{g}},\mathbf{s}_g$ the mean and standard deviation over valid frames
and a bottleneck of 128, and
$\mathbf{e}=\mathbf{B}\LN([\bm{\mu};\bm{\sigma}])/\|\mathbf{B}\LN([\bm{\mu};\bm{\sigma}])\|\in\R^{256}$.

\paragraph{Losses.} The \score{} target is a Gaussian of width $\sigma$ integrated
over each anchor's bin $[b_m,b_{m+1})$ and renormalized over the support,
\begin{equation}
  q_m(y)\propto\Phi\Bigl(\frac{b_{m+1}-y}{\sigma}\Bigr)-\Phi\Bigl(\frac{b_m-y}{\sigma}\Bigr),\qquad
  \mathcal{L}_{\score}=-\sum_m q_m(y)\log p_m+\lambda\,\mathrm{Huber}_\delta(\hat y,y),
\end{equation}
with $\sigma=0.4$, $\lambda=0.5$, $\delta=0.5$ for MOS and $\sigma=2$\,dB,
$\lambda=0.05$, $\delta=3$\,dB for SNR. The additive angular margin loss uses
$s=30$ and a margin warmed up linearly to 0.2 over 2k steps, applied to the test
and enrollment embeddings of the verification pairs and to two 3-s auxiliary
crops per example, against 5{,}994 class centres (held-out speakers are never
positive). Binary cross-entropy serves VoiceAuth, noise detection and the extra
decisions; label-smoothed (0.05) cross-entropy serves noise type.

\paragraph{Extra decisions.} The parameters of an extra decision $t$ are the
token $\mathbf{d}_t\in\R^{512}$ (one row of a separate matrix of extra tokens), the
13 mixture logits of $\mathbf{F}^{(t)}$, the highway (LayerNorm over 2{,}048
features, dense $2048\to256$), and the head (LayerNorm over $512+256+128$ features,
dense to 256, SiLU, dense to 2): 761{,}103 parameters in all. In the add-on, the
model is initialized from a trained checkpoint in which every core parameter must
be present with the same shape, the extra parameters keep their random
initialization, and the optimizer maps the updates of every core parameter to
zero. The extra token is a separate parameter, so decoupled weight decay cannot
shrink the frozen tokens. Training examples are drawn class-balanced, cropped to a
random 10\,s (shorter utterances are zero-padded and masked) and set to a random
presentation level; evaluation uses the centred 10\,s at $-25$\,dBFS.

\paragraph{Converting earlier checkpoints.} The earlier code used one context
projection per \score{} family, added to all its decision states, and fed the
binaural-cue highway (a learned constant for mono clips) into the \monomos{}
context. To load its checkpoints (as the base of the add-ons C1--C5 of
\cref{app:results}), the shared projections
are tiled per dimension and the constant highway term of \monomos{} is folded into
its bias; \monomos{} outputs for mono input and \spatialmos{} outputs for stereo
input are then those of the earlier model. The fold is the only arithmetic in the
conversion, consistent with the \monomos{} scores being the only outputs that
differ (by round-off) in \cref{tab:guarantees}(iii).

\begin{table}[ht]
  \caption{Hyperparameters.}
  \label{tab:hparams}
  \centering
  \begin{small}
  \begin{tabular}{@{}lL{0.72\linewidth}@{}}
    \toprule
    Encoder & Gemma~4 E2B Conformer, 12 layers, width 1024, 128 log-mel bands,
      10-ms hop, $4\times$ sub-sampling to 25\,Hz; frozen (zero updates); 13 taps;
      output projection used only by \egn{} \\
    Layer mixtures & $2\times13$ softmax logits (quality, speaker), RMS-normalized taps;
      13 more for an added decision \\
    Trunk & \egtwo{} text backbone; fully fine-tuned (frozen in the frozen control and
      in the add-on; random in the random control); rematerialized \\
    Sequence & \tok{BOS}, \tok{STEREO}, \tok{SEP}$_1$, 8 enrollment tokens,
      \tok{SEP}$_2$, $\le250$ audio tokens, 17 decision tokens (18 with an added
      decision) at one shared position; width 512; learned scale $\tau$ initialized to
      $\sqrt{512}$ \\
    \score{} anchors & MOS: $1.0,1.5,\dots,5.0$ (9); SNR: $-10,-7.5,\dots,40$\,dB (21) \\
    Loss weights & \monomos{} 1, \spatialmos{} 1, VoiceAuth 1, AAM 1, noise detection 0.5,
      noise type 0.5, SNR 0.5; added decision 1 \\
    Optimizer & AdamW, $\beta=(0.9,0.98)$, weight decay 0.01 on kernels; per-group
      global-norm clipping at 1.0; warm-up then cosine decay to 5\% of the peak \\
    Learning rates & trunk (and \egn{}'s \texttt{embed\_audio}) $5\cdot10^{-5}$; speaker
      branch $10^{-3}$ ($10^{-4}$ in the \texttt{joint} stage); heads, tokens and
      adapters $5\cdot10^{-4}$; add-on: new parameters $5\cdot10^{-4}$, all others
      frozen \\
    Batch & 64 examples (16 per task family in \texttt{joint} and single-stage;
      VoiceAuth : noise = 1 : 1 in \texttt{pre}) + $2\times$ 3-s auxiliary crops per
      example; \texttt{speaker}: 128 utterances $\times$ 2 crops; add-on: 64 spoofing
      examples \\
    Steps & single-stage 6k (warm-up 500); \texttt{pre} 10k (500); \texttt{speaker}
      20k (1k); \texttt{joint} 6k (500); add-on 4k or 1k (500) \\
    Regularization & head dropout 0.1; augmented spatial windows with probability 0.5;
      stereo left/right swap = sign flip of the level and time differences \\
    Input & 10-s main input (160{,}000 samples), 6-s enrollment; presentation level
      $-25$\,dBFS at evaluation, random in training \\
    Evaluation & validation every 2k steps (2.5k in \texttt{pre}, 1k in the add-on),
      monitoring only; test, external \monomos{} and VoxCeleb1-O once, after training \\
    Hardware & 1 TPU v5e chip per run; about 1.3--2 steps/s \\
    \bottomrule
  \end{tabular}
  \end{small}
\end{table}

\FloatBarrier
\section{Data}
\label{app:data}

\begin{table}[ht]
  \caption{Data sets and splits.}
  \label{tab:datafull}
  \centering
  \begin{small}
  \setlength{\tabcolsep}{3pt}
  \begin{tabular}{@{}L{0.14\linewidth}L{0.24\linewidth}L{0.14\linewidth}L{0.10\linewidth}L{0.15\linewidth}L{0.16\linewidth}@{}}
    \toprule
    Task & Source & Train & Val & Test & Split rule \\
    \midrule
    \spatialmos{} (9 dims) & 10 rating campaigns: 10{,}432 pristine stereo clips &
      8{,}285 (+ extra 10-s windows of training groups) & 920 & 1{,}227 & hash of the
      source group (80/10/10); cross-campaign aliases merged \\
    \monomos{} (4 dims) & 11 pooled sources + an external set & 21{,}722 & 1{,}491 (355
      external) & 3{,}308 (351 external) & hash of the underlying speaker, participant or
      source (5\% val, 10\% test); external set in val/test only \\
    VoiceAuth & VoxCeleb2 dev: 5{,}994 speakers, $\approx$1.09M utterances & 4{,}795
      speakers & 2{,}048 trials & 4{,}096 trials; all pairs: 25{,}016 genuine, 8.36M
      impostor over 495 speakers & speakers with id mod 10 $\in\{0,5\}$ held out \\
    VoxCeleb1-O (cleaned) & 40 speakers, 4{,}708 utterances in the trials (first 10\,s) &
      -- & -- & 37{,}611 trials & disjoint from VoxCeleb2 \\
    Noise detection, type, SNR & real recordings of 6 noise classes + read speech &
      10{,}962 noise crops after the level guard; 12{,}000 speech clips & 1{,}536 &
      3{,}072 (2{,}458 noisy) & by recording and shard; re-mixed every example \\
    Spoofing & ASVspoof~5 track~1 (\cref{tab:asvspoof}) & 182{,}357 & 4{,}096 &
      16{,}384 & official sets (disjoint speakers); balanced subsets of dev and eval \\
    \bottomrule
  \end{tabular}
  \end{small}
\end{table}

\paragraph{The \monomos{} leak and its fix.} The earlier split hashed a group key
built from file names. For several sources the key did not identify the speaker
or the source recording (system prefixes and processing variants of the same
utterance received different keys), so variants of the same speech landed in
different splits. The new key is the underlying speaker, participant or source,
found by an ordered list of rules (VCTK speaker, DNS speaker, LibriVox reader,
rating-campaign participant, named person, and so on) with system prefixes
stripped; external-set people are evaluation-only. We validated the new split on
all 26{,}521 keys with an independent re-implementation of the hash, byte
hashes and energy envelopes of every clip (\cref{tab:leak}). The validation and
test sets also became more representative: the earlier test set was 76\% one
directory (2{,}500 clips of 30 VCTK speakers), whereas the largest source family of
the current test set is 26\%.

\begin{table}[ht]
  \caption{Leakage checks of the \monomos{} split before (earlier) and after (current)
  the fix. Envelope: correlation of the frame-energy envelopes of two clips.}
  \label{tab:leak}
  \centering
  \begin{small}
  \begin{tabular}{@{}lcc@{}}
    \toprule
    Check & Earlier & Current \\
    \midrule
    Test clips sharing source speech with a training clip & 68\% & 0 \\
    Test clips with a speaker who is also in training & 93\% & 0 \\
    Evaluation clips byte-identical to a clip of another split & 287 & 0 \\
    Evaluation clips with a training match, envelope $r>0.999$ (val / test) & 294 / 169 & 0 / 0 \\
    Test clips with a validation match, envelope $r>0.999$ & 9 & 0 \\
    VCTK speakers in more than one split & 32 of 88 & 0 \\
    DNS speakers in more than one split & 14 of 157 & 0 \\
    Named people in both training and evaluation & 13 of 17 & 0 \\
    \bottomrule
  \end{tabular}
  \end{small}
\end{table}

\paragraph{\spatialmos{} aliases.} Some campaigns re-used clips of other campaigns
under other names (for example the same scene at 70 and 75\,dB presentation
level). Merging these aliases into one source group moves 288 of 10{,}432 clips
and removes all 19 cross-split pairs with envelope $r>0.999$.

\paragraph{Noise mixtures and the level guard.} Speech and noise are re-paired for
every example: SNR uniform in $[-5,30]$\,dB relative to the \emph{active} speech
level, presentation level uniform in $[-35,-15]$\,dBFS, and 20\% clean examples.
The six classes are wind, babble, traffic, music, stationary noise (hum and hiss)
and impulsive noise. In the earlier pools, 34\% of the traffic training crops came
from one source at $-70$ to $-106$\,dBFS (median $-83$\,dBFS, some digital
silence with toggling least significant bits), which the mixer amplified by a
median of 46\,dB; their content above 2\,kHz was quantization noise. The current pools drop
crops below $-60$\,dBFS (1{,}038 training crops: 859 traffic, 178 wind, 1 music;
129 validation and 271 test crops) and normalizes the rest to $-20$\,dBFS before
mixing. The evaluation pools repeat some recordings: the 512 test crops of
stationary and impulsive noise come from 18 and 36 distinct recordings.

\begin{table}[ht]
  \caption{ASVspoof~5 track-1 data used here. Attacks differ between the three
  sets; codec and transmission conditions occur only in evaluation.}
  \label{tab:asvspoof}
  \centering
  \begin{small}
  \setlength{\tabcolsep}{4pt}
  \begin{tabular}{@{}lrrrlrl@{}}
    \toprule
    Set & Utterances & Bona fide & Spoofed & Attacks (utterances each) & Speakers & Codecs \\
    \midrule
    Training (all) & 182{,}357 & 18{,}797 & 163{,}560 & A01--A08 (20{,}445) & 400 & none \\
    Development subset (of 140{,}950) & 4{,}096 & 2{,}048 & 2{,}048 & A09--A16 (241--275) & 692 & none \\
    Evaluation subset (of 680{,}774) & 16{,}384 & 8{,}192 & 8{,}192 & A17--A32 (448--558) & 737 & 74.5\% (C01--C11) \\
    \bottomrule
  \end{tabular}
  \end{small}
\end{table}

\paragraph{ASVspoof~5.} We use 16-kHz copies of the official track-1 training,
development and evaluation sets (ODC-By~1.0). The development and evaluation
subsets are fixed class-balanced random samples (seed 0); 26 development
utterances without an audio copy were skipped. A balanced random subset leaves
the expected EER unchanged but not the challenge's prior-weighted cost function,
which we therefore do not report.

\paragraph{Stereo clips and binaural cues.} Stereo clips (24\,kHz) are resampled
to 16\,kHz and the encoder sees the mid channel. The 8 binaural cues, each scaled to
$O(1)$ and clipped to $[-5,5]$, are computed on the same 10-s window: the
interaural level difference (in units of 10\,dB); interaural coherence; the
side-to-mid energy ratio; the standard deviations of the per-frame level
difference and coherence over active 50-ms frames; the interaural time difference
from GCC-PHAT \citep{knapp1976gcc} within $\pm1$\,ms; the correlation of the left
and right envelopes; and the spectral centroid of the side signal relative to
Nyquist.

\paragraph{Acoustic descriptor.} The 40-D position-free descriptor contains frame
energy percentiles and level statistics, an activity ratio, the band spectral
shapes of active and inactive frames and their difference (8 bands each),
spectral flatness and centroid of active and inactive frames, energy modulation
at two lags, kurtosis, crest factor and level standard deviation.

\FloatBarrier
\section{Additional Results}
\label{app:results}

We refer to the runs by short names: A2 is the headline model (\egl{},
curriculum, speaker- and source-disjoint splits); A1 is the same recipe on the
splits of the earlier version; D adds spoofing to A2 as a frozen-base add-on and
B2 trains it jointly with the A2 recipe; C1--C5 add spoofing to the curriculum
model trained on the earlier splits (three 4k-step replicas and two 1k-step
runs).

\begin{table}[ht]
  \caption{Per-dimension test PCC. The first nine columns are \spatialmos{} (G
  overall, N noise, E excitation, S speech, LOUD loudness, LOC localization, STAB
  stability, ART artifacts, NB noise behaviour); M- = \monomos{} (pooled test set);
  X- = external \monomos{} set. A1 uses the earlier test sets. The add-on D has
  exactly the outputs of A2.}
  \label{tab:perdim}
  \centering
  \begin{footnotesize}
  \setlength{\tabcolsep}{2.6pt}
  \resizebox{\linewidth}{!}{%
  \begin{tabular}{@{}lccccccccccccccccc@{}}
    \toprule
    Model & G & N & E & S & LOUD & LOC & STAB & ART & NB & M-S & M-N & M-G & M-E & X-S & X-N & X-G & X-E \\
    \midrule
    A2 (headline) & 0.827 & 0.850 & 0.836 & 0.767 & 0.805 & 0.761 & 0.732 & 0.683 & 0.666 &
      0.814 & 0.910 & 0.859 & 0.874 & 0.732 & 0.710 & 0.758 & 0.751 \\
    A1 (earlier splits) & 0.821 & 0.858 & 0.823 & 0.754 & 0.799 & 0.752 & 0.722 & 0.665 & 0.649 &
      0.795 & 0.857 & 0.820 & 0.835 & 0.735 & 0.713 & 0.755 & 0.750 \\
    B2 (spoofing, joint) & 0.829 & 0.851 & 0.837 & 0.765 & 0.805 & 0.762 & 0.731 & 0.683 & 0.664 &
      0.816 & 0.910 & 0.858 & 0.873 & 0.729 & 0.708 & 0.746 & 0.743 \\
    \bottomrule
  \end{tabular}%
  }
  \end{footnotesize}
\end{table}

\begin{table}[ht]
  \caption{Noise decisions on the test set: per-class noise-type recall (\%), SNR
  error on noisy clips and on all clips (clean target 37.5\,dB), and the fraction
  of clean clips predicted at $\ge30$\,dB. A1 uses the earlier noise pools.}
  \label{tab:noise}
  \centering
  \begin{small}
  \setlength{\tabcolsep}{3.5pt}
  \begin{tabular}{@{}lcccccccccc@{}}
    \toprule
    Model & Wind & Babble & Traffic & Music & Stat. & Impul. & \begin{tabular}[c]{@{}c@{}}SNR MAE\\noisy (dB)\end{tabular} &
    \begin{tabular}[c]{@{}c@{}}SNR MAE\\all (dB)\end{tabular} & \begin{tabular}[c]{@{}c@{}}within\\3\,dB (\%)\end{tabular} &
    \begin{tabular}[c]{@{}c@{}}clean\\$\ge$30\,dB (\%)\end{tabular} \\
    \midrule
    A2 (headline) & 98.0 & 99.8 & 81.7 & 97.1 & 60.1 & 88.3 & 1.14 & 0.97 & 93.4 & 99.0 \\
    A1 (earlier splits) & 98.8 & 99.8 & 82.9 & 97.6 & 66.0 & 85.9 & 1.11 & 0.96 & 93.5 & 98.9 \\
    B2 (spoofing, joint) & 98.5 & 99.8 & 78.8 & 96.8 & 73.1 & 67.1 & 1.18 & 1.01 & 92.6 & 99.0 \\
    \bottomrule
  \end{tabular}
  \end{small}
\end{table}

\begin{table}[ht]
  \caption{Per-dimension \spatialmos{} test PCC and noise-type recall (\%) of the
  design comparisons on the earlier splits (seed means; \monomos{} omitted).}
  \label{tab:perdimold}
  \centering
  \begin{footnotesize}
  \setlength{\tabcolsep}{2.6pt}
  \resizebox{\linewidth}{!}{%
  \begin{tabular}{@{}lccccccccccccccc@{}}
    \toprule
    Model & G & N & E & S & LOUD & LOC & STAB & ART & NB & Wind & Babble & Traffic & Music & Stat. & Impul. \\
    \midrule
    \egl{}, curriculum & 0.818 & 0.858 & 0.818 & 0.752 & 0.792 & 0.750 & 0.714 & 0.665 & 0.641 & 98 & 100 & 82 & 97 & 69 & 88 \\
    \egn{}, curriculum & 0.801 & 0.844 & 0.812 & 0.693 & 0.765 & 0.718 & 0.656 & 0.587 & 0.566 & 98 & 100 & 84 & 97 & 62 & 87 \\
    \egl{}, single-stage & 0.822 & 0.857 & 0.824 & 0.748 & 0.794 & 0.756 & 0.718 & 0.660 & 0.647 & 97 & 100 & 73 & 97 & 55 & 85 \\
    \egn{}, single-stage & 0.795 & 0.830 & 0.803 & 0.698 & 0.764 & 0.711 & 0.655 & 0.592 & 0.572 & 94 & 99 & 73 & 96 & 59 & 75 \\
    \bottomrule
  \end{tabular}%
  }
  \end{footnotesize}
\end{table}

\begin{table}[ht]
  \caption{Validation over training of the A-runs and B2 (2k / 4k / 6k steps of the
  joint stage). Mono ext.: the external validation half (355 clips).}
  \label{tab:dynamics}
  \centering
  \begin{small}
  \setlength{\tabcolsep}{3.5pt}
  \begin{tabular}{@{}lcccccc@{}}
    \toprule
    Run & Spatial PCC & Mono PCC & Mono ext.\ PCC & Noise type \% & SNR MAE (dB) & Spoof dev EER \% \\
    \midrule
    A2 & 0.768 / 0.773 / 0.775 & 0.866 / 0.874 / 0.879 & 0.769 / 0.787 / 0.784 & 81.5 / 81.3 / 81.5 & 1.66 / 1.43 / 1.15 & -- \\
    A1 & 0.770 / 0.776 / 0.775 & 0.856 / 0.860 / 0.876 & 0.780 / 0.787 / 0.782 & 80.3 / 85.0 / 84.5 & 1.59 / 1.28 / 1.08 & -- \\
    B2 & 0.773 / 0.776 / 0.776 & 0.866 / 0.872 / 0.877 & 0.768 / 0.776 / 0.776 & 81.5 / 82.2 / 82.8 & 1.37 / 1.26 / 1.22 & 3.4 / 2.7 / 3.7 \\
    \bottomrule
  \end{tabular}
  \end{small}
\end{table}

\begin{table}[ht]
  \caption{The \texttt{pre} stage of the curriculum on the earlier splits (validation
  every 2.5k steps; training losses are means over the last 500 steps, logged with
  their loss weight of 0.5).}
  \label{tab:pre}
  \centering
  \begin{small}
  \setlength{\tabcolsep}{4pt}
  \resizebox{\linewidth}{!}{%
  \begin{tabular}{@{}lcccccc@{}}
    \toprule
    Stage & Noise type \% (2.5k/5k/7.5k/10k) & SNR MAE dB (2.5k/5k/7.5k/10k) & Noise det.\% & AP EER\% & Train type loss & Train SNR loss \\
    \midrule
    \egl{} & 81.9 / 83.7 / 86.2 / 84.7 & 1.46 / 1.18 / 1.10 / 1.05 & 99.41 & 3.27 & 0.24 & 0.76 \\
    \egn{} & 80.1 / 83.6 / 84.5 / 85.8 & 1.51 / 1.21 / 1.05 / 1.02 & 99.28 & 3.32 & 0.22 & 0.73 \\
    \bottomrule
  \end{tabular}%
  }
  \end{small}
\end{table}

\begin{figure}[ht]
  \centering
  \includegraphics[width=0.8\linewidth]{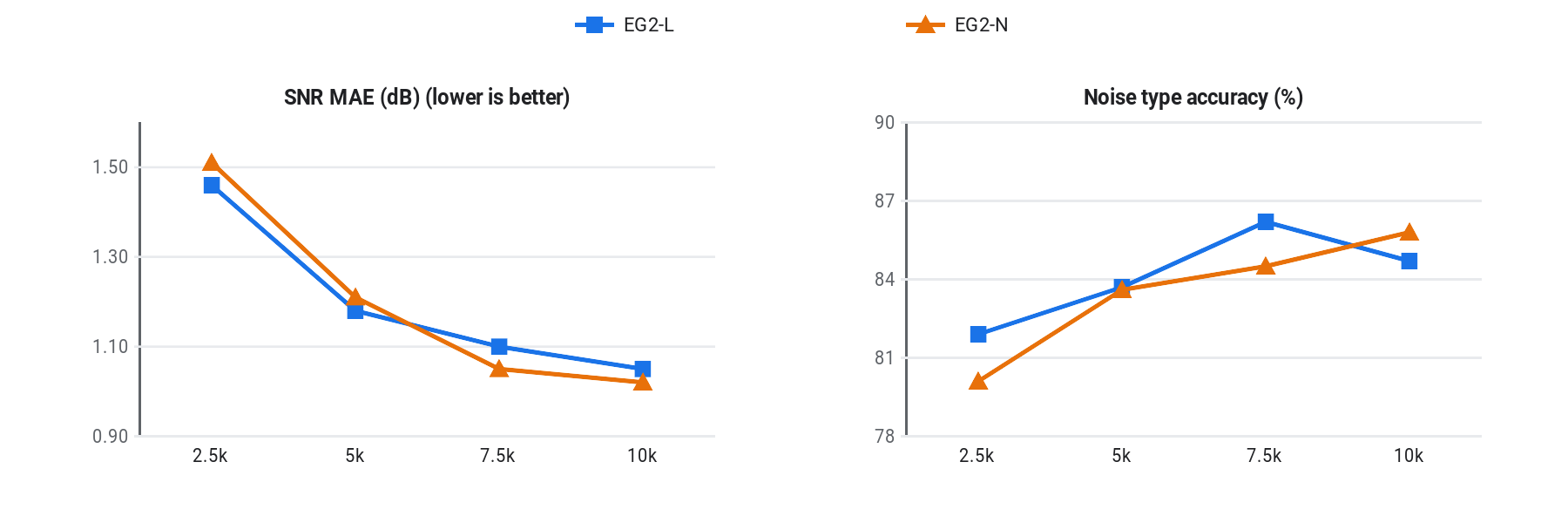}
  \caption{The \texttt{pre} stage on the earlier splits (validation). Left: SNR MAE
  (dB, lower is better); right: noise-type accuracy (\%).}
  \label{fig:pre}
\end{figure}

\paragraph{The \texttt{pre} stage under-fits the noise tasks.} Validation SNR error
falls from 1.46--1.51\,dB at 2.5k steps to 1.18--1.21\,dB at 5k and then flattens
at 1.02--1.05\,dB (\cref{tab:pre,fig:pre}). The training noise-type loss ends at
0.22--0.24, about twice its floor of 0.12 under label smoothing. Half of every
\texttt{pre} batch is noise data (a quarter in the joint stage), so 10k \texttt{pre}
steps see about 3.3$\times$ as many noise examples as a 6k single-stage run, yet
\egl{} ends \texttt{pre} no better than its single-stage runs. A higher trunk
learning rate or a longer \texttt{pre} stage are the likely remedies and were not
tested.

\begin{table}[ht]
  \caption{Speaker verification against published systems (VoxCeleb1-O cleaned
  list; published numbers use full-length utterances; ours use the first 10\,s).
  $^\dagger$From the paper summary.}
  \label{tab:sv}
  \centering
  \begin{small}
  \resizebox{\linewidth}{!}{%
  \begin{tabular}{@{}lllcc@{}}
    \toprule
    System & Training data & Encoder & V1O EER & minDCF \\
    \midrule
    Qwen-Audio-Jev \citep{qwenaudiojev2026} & -- & audio LLM & 6.50\%$^\dagger$ & -- \\
    SUPERB frozen features + x-vector head \citep{yang2021superb} & VoxCeleb1 & frozen SSL & 3.8--6.0\% & -- \\
    \gjeg{}, single-stage (earlier splits, seeds 42 / 43) & VoxCeleb2, 80\% of speakers & frozen Conformer & 3.02 / 3.04\% & 0.408 / 0.431 \\
    \gjeg{}, curriculum (cosine) & same & frozen Conformer & 1.85\% & 0.292 \\
    \gjeg{}, curriculum (AS-Norm, 300) & same & frozen Conformer & 1.74\% & 0.265 \\
    ECAPA-TDNN, $C=512$ / 1024 \citep{desplanques2020ecapa} & VoxCeleb2 & trained & 1.01\% / 0.87\% & 0.127 / 0.107 \\
    MFA-Conformer, scratch / ASR-pretrained \citep{zhang2022mfaconformer} & VoxCeleb2 & fine-tuned & 0.64\% / 0.48\% & -- \\
    WavLM, fine-tuned \citep{chen2022wavlm} & VoxCeleb2 & fine-tuned & 0.38\% & -- \\
    \bottomrule
  \end{tabular}%
  }
  \end{small}
\end{table}

\paragraph{Verification.} On the 495 held-out VoxCeleb2 test speakers the
all-pairs cosine reaches 2.90\% EER and 70.6\% TPR at a false-acceptance rate of
$10^{-4}$; these segments are at most 6\,s long, so they are not comparable with
published full-length results. On the 4{,}096 in-distribution VoxCeleb2 trials
scored with the fused logit \cref{eq:va}, EER is 3.2\%. We do not report TPR at
$10^{-4}$ on VoxCeleb1-O: with 18{,}809 impostor trials it rests on one impostor
(\cref{app:stats}).

\begin{table}[ht]
  \caption{Spoofing runs in detail: development EER (\%) during training, evaluation
  EER, AUC and detection rate at 1\% bona fide false alarms (TPR), and accuracy at
  the default threshold (logit 0) on development and evaluation data.}
  \label{tab:spoofdetail}
  \centering
  \begin{small}
  \setlength{\tabcolsep}{4pt}
  \begin{tabular}{@{}lccccccccccc@{}}
    \toprule
    Run & 0.5k & 1k & 2k & 3k & 4k & 6k & Eval EER & Eval AUC & Eval TPR & Dev acc. & Eval acc. \\
    \midrule
    D (add-on to A2) & -- & 2.7 & 2.6 & 3.6 & 3.6 & -- & 13.9 & 0.931 & 34.5 & 87.1 & 69.3 \\
    C1 (add-on) & -- & 3.0 & 4.2 & 3.7 & 3.5 & -- & 14.0 & 0.933 & 34.0 & 84.5 & 67.2 \\
    C2 (add-on) & -- & 1.6 & 8.5 & 5.4 & 3.7 & -- & 15.0 & 0.925 & 33.8 & 84.4 & 67.9 \\
    C3 (add-on) & -- & 1.7 & 2.4 & 3.5 & 3.5 & -- & 14.5 & 0.930 & 33.6 & 87.6 & 69.3 \\
    C4 (add-on) & 6.2 & 3.2 & -- & -- & -- & -- & 14.9 & 0.926 & 32.0 & 87.2 & 69.9 \\
    C5 (add-on) & 2.0 & 2.7 & -- & -- & -- & -- & 14.1 & 0.931 & 32.5 & 87.2 & 69.6 \\
    B2 (joint) & -- & -- & 3.4 & -- & 2.7 & 3.7 & 16.6 & 0.914 & 32.8 & 89.6 & 71.8 \\
    \bottomrule
  \end{tabular}
  \end{small}
\end{table}

\begin{figure}[!ht]
  \centering
  \begin{minipage}{0.55\linewidth}
  \input{figures/spoof_curves}
  \end{minipage}
  \caption{ASVspoof~5 EER during training. Lines: development set (unseen attacks,
  no codecs). Filled markers: evaluation set (unseen attacks and codecs) at the
  final step.}
  \label{fig:spoof}
\end{figure}
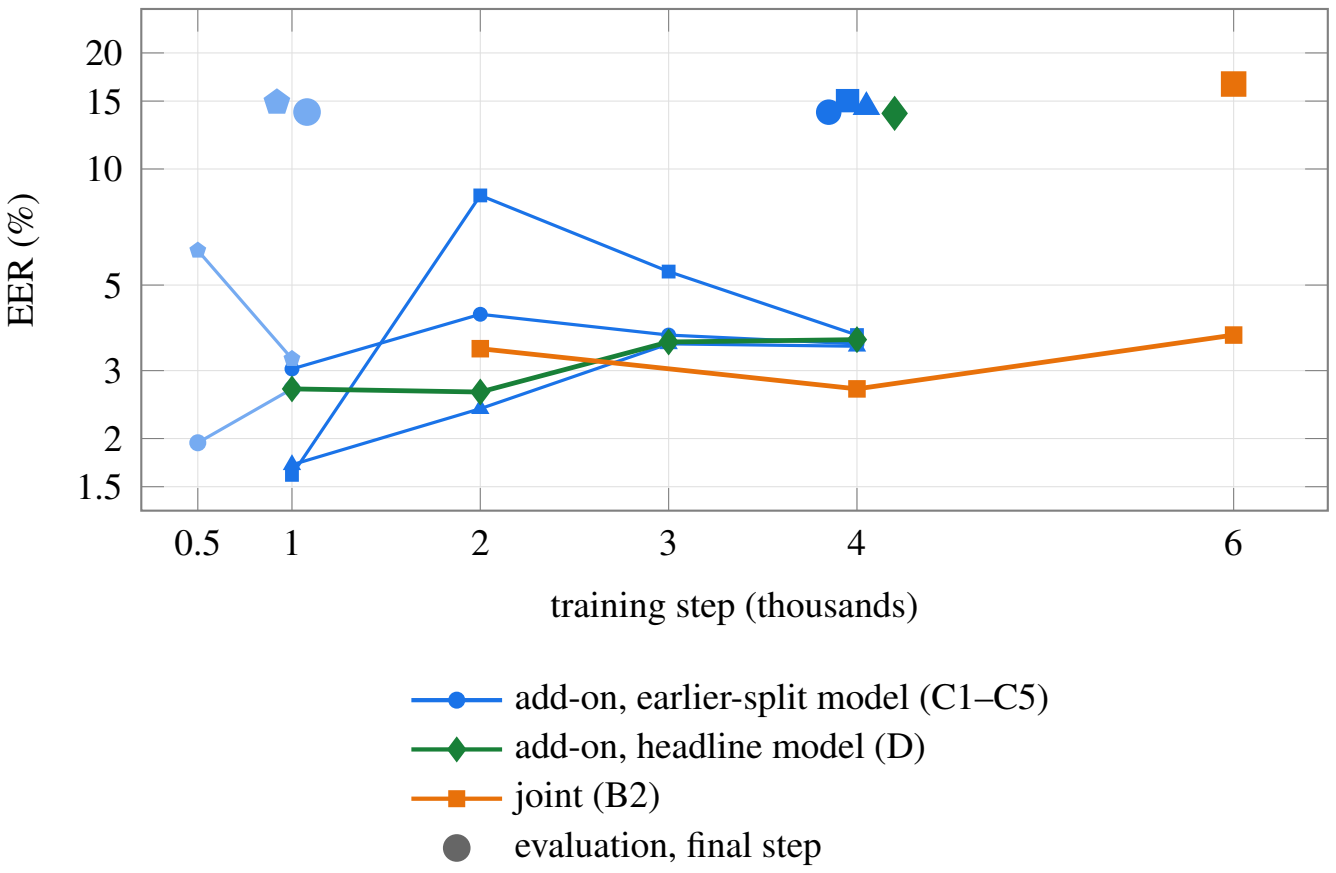

\paragraph{Development and evaluation disagree.} On the development set (attacks
unseen in training, no codecs) the add-ons reach 1.6--3.2\% EER at 1k steps and
then fluctuate or drift up, which suggests over-fitting; yet stopping at 1k steps
does not help on the evaluation set (C4, C5: 14.9\% and 14.1\%). Accuracy at the
default threshold falls from 84--88\% on development data to 67--70\% on evaluation
data. Most evaluation utterances are coded, and neither training nor development
data contain codecs, so the development set cannot select for codec robustness and
the threshold does not transfer. With equal numbers of examples (B2 sees about 77k
spoofing examples, the 1k-step add-ons 64k), the add-ons still beat joint training.

\paragraph{Unchanged outputs, run by run.} The add-on D against the headline model A2, both run by the released
inference tool on the 152 recordings of \cref{sec:addon}: all 2{,}904 output values
of the 16 decisions, and the 608 \monomos{} spreads, are bit-identical. The add-on C3 against its
base (the curriculum model of the earlier splits, whose checkpoint is converted to
the current parameter layout; \cref{app:impl}): 2{,}633 of 2{,}904 values are
bit-identical, and the other 271, all \monomos{} scores, differ by at most
$9.5\cdot10^{-7}$, consistent with the conversion's folded bias being computed once
in the training job and once in the inference tool. On the 120 genuine binaural
recordings the add-ons' largest spoofing probability is $5.9\cdot10^{-8}$ (D) and $1.0\cdot10^{-7}$ (C3).

\FloatBarrier
\section{The Earlier Splits}
\label{app:repro}

The earlier version of this paper grouped \monomos{} clips by file-name keys,
which let source speech and speakers cross splits (\cref{app:data}). A1 runs the
curriculum in the current code base on those earlier splits, from the same two
initial stages. \Cref{tab:repro} compares it with the earlier version's two seeds.
Every metric is within about the earlier seed or replicate spread except external
\monomos{} ($-0.013$; a same-seed replicate moved it by 0.011), noise detection
($+0.2$ points) and the SNR error ($+0.03$ to $+0.06$\,dB); the current code trains
clean noise examples towards 37.5\,dB instead of masking their SNR, and its noise
evaluation mixtures are not the same draws as the earlier ones. On the corrected
splits (A2) the external \monomos{} correlation is the same as in A1 (0.738)
although its speakers no longer appear in training, so the leak made the earlier
pooled test set uninformative rather than inflating the model's accuracy on new
speakers.

\begin{table}[ht]
  \caption{Earlier version (two seeds) versus A1, the same recipe in the current code, earlier test sets.}
  \label{tab:repro}
  \centering
  \begin{small}
  \setlength{\tabcolsep}{4pt}
  \resizebox{\linewidth}{!}{%
  \begin{tabular}{@{}lcccccccccc@{}}
    \toprule
    Run & Spatial & Mono & Mono ext. & AP EER\% & AP TPR\% & V1O EER\% & V1O minDCF & Noise det.\% & Noise type\% & SNR (dB) \\
    \midrule
    Earlier version, seed 42 & 0.757 & 0.828 & 0.751 & 2.91 & 70.7 & 1.85 & 0.284 & 99.06 & 88.7 & 1.08 \\
    Earlier version, seed 43 & 0.756 & 0.830 & 0.752 & 2.93 & 70.7 & 1.86 & 0.299 & 99.02 & 89.5 & 1.05 \\
    A1 (current code) & 0.760 & 0.827 & 0.738 & 2.90 & 70.6 & 1.83 & 0.295 & 99.28 & 88.5 & 1.11 \\
    \bottomrule
  \end{tabular}%
  }
  \end{small}
\end{table}

\FloatBarrier
\section{Parameters and Compute}
\label{app:cost}

\begin{table}[ht]
  \caption{\gj{}-specific parameters of the core model and of the spoofing add-on,
  counted from the checkpoints (width 512).}
  \label{tab:params}
  \centering
  \begin{small}
  \begin{tabular}{@{}L{0.70\linewidth}r@{}}
    \toprule
    Module & Parameters \\
    \midrule
    Layer mixtures (quality, speaker) & 26 \\
    Quality, acoustic and binaural-cue highways & 567{,}616 \\
    Decision tokens ($17\times512$), their LayerNorm, \tok{BOS}/\tok{SEP} tokens, scale & 11{,}265 \\
    Audio adapter: Dense $1024\to512$ + LayerNorm & 525{,}824 \\
    Enrollment summary (8 queries, 4-head cross-attention) & 1{,}580{,}544 \\
    \tok{STEREO} token projection & 132{,}608 \\
    \monomos{} \score{} head + per-dimension contexts & 1{,}056{,}777 \\
    \spatialmos{} \score{} head + per-dimension contexts & 3{,}222{,}025 \\
    VoiceAuth margin + fusion scalars & 2{,}053 \\
    Noise detection MLP; noise type MLP & 231{,}938; 232{,}966 \\
    SNR \score{} head + context & 471{,}573 \\
    Speaker branch (TDNN + pooling) & 3{,}153{,}280 \\
    \midrule
    Total, core & 11{,}188{,}495 \\
    Speaker class centres (training; optional AS-Norm cohort) & 1{,}534{,}464 \\
    \midrule
    Spoofing add-on: token, layer mixture, highway, head & 761{,}103 \\
    \bottomrule
  \end{tabular}
  \end{small}
\end{table}

The core model has 452.4M parameters: the 303.3M Conformer, the 136.4M trunk,
11.2M \gj{}-specific parameters and 1.5M speaker class centres. The per-dimension
context projections add 3.1M parameters to the earlier layout and negligible
compute. A 10-s clip costs $\approx$234\,GFLOP ($\approx$150 for the Conformer,
$\approx$84 for the trunk), computed from the module definitions and not measured
on a device. A 6-s enrollment adds a Conformer pass of $\approx$91\,GFLOP; the
released inference tool runs that pass on an all-zero enrollment even when there is
none, which a skip path would remove without changing any output. One added
decision costs $\approx$0.31\,GFLOP (one trunk token plus its private mixture,
highway and head). The context cache of \cref{cor:subset} holds
$24\times262\times1{,}024\approx6.4$M values, $\approx$12.9\,MB in bfloat16.

\FloatBarrier
\section{Numerical Check of the Guarantees}
\label{app:numerics}

A standalone NumPy script reads the 411 text-model tensors (136{,}391{,}704 values)
of the public \egtwo{} checkpoint, converts them from bfloat16 and runs a line-by-line
transcription of the reference forward pass, extended to return every layer's
residual state. Inputs are 262 context tokens and 17 decision tokens, all random
unit-RMS vectors, with positions $0$--$261$ for the context and 262 for every decision
token, the Jev mask with enrollment isolation and the VoiceAuth slot at index 13.
Each operation is compared with the base run; ``relative'' is
$\|\Delta\|/\|\mathbf{z}\|$ over the compared outputs (mean final norm 27.26).

\begin{table}[ht]
  \caption{Full output of the numerical check in float64 (669\,s on CPU) and float32
  (415\,s). The bfloat16 weights are exact in both precisions.}
  \label{tab:numerics}
  \centering
  \begin{small}
  \resizebox{\linewidth}{!}{%
  \begin{tabular}{@{}llcc@{}}
    \toprule
    Test & Quantity & float64 & float32 \\
    \midrule
    Append an 18th decision & 17 existing outputs: max $|\Delta|$ / relative & $1.28\cdot10^{-12}$ / $5.8\cdot10^{-14}$ & $3.5\cdot10^{-4}$ / $1.4\cdot10^{-5}$ \\
     & valid context, all 24 layers: max $|\Delta|$ & $3.39\cdot10^{-12}$ & $1.1\cdot10^{-3}$ \\
    Insert the new token at index 5 & 17 existing outputs: max $|\Delta|$ & $1.28\cdot10^{-12}$ & $3.2\cdot10^{-4}$ \\
     & new output vs appended: max $|\Delta|$ & $8.4\cdot10^{-14}$ & $1.6\cdot10^{-5}$ \\
    SNR decision alone & SNR output: max $|\Delta|$ & $4.1\cdot10^{-13}$ & $5.5\cdot10^{-5}$ \\
     & context except enrollment, all layers & $6.8\cdot10^{-12}$ & $1.3\cdot10^{-3}$ \\
    Reverse the 17 decision tokens & 17 outputs, un-permuted: max $|\Delta|$ & $3.2\cdot10^{-13}$ & $9.1\cdot10^{-5}$ \\
    Enrollment of another speaker & 16 non-VoiceAuth outputs; non-enrollment context & 0; 0 & 0; 0 \\
     & VoiceAuth output: relative change & 0.473 & 0.473 \\
    No enrollment & 16 non-VoiceAuth outputs; VoiceAuth relative change & 0; 0.411 & 0; 0.411 \\
    8-s clip padded to 10\,s & shared position: max $|\Delta|$ & $2.97\cdot10^{-12}$ & $8.3\cdot10^{-4}$ \\
     & per-slot positions after the padded context: relative & 1.137 & 1.137 \\
    Queries attend to each other & append: relative (per decision, min--max) & 0.382 (0.176--1.765) & 0.382 \\
     & SNR decision alone: relative & 0.610 & 0.610 \\
    Fully bidirectional & append: relative (per decision, min--max) & 0.759 (0.271--2.262) & 0.759 \\
     & append: context, final layer, relative & 0.841 & 0.841 \\
     & SNR decision alone: relative & 0.828 & 0.828 \\
    \bottomrule
  \end{tabular}%
  }
  \end{small}
\end{table}

These random-token outputs have unit-RMS inputs and are not trained states, so
float32 differences after a change in the number of tokens are larger here than
on the trained checkpoints of \cref{tab:guarantees}(iii), where every output
except the converted \monomos{} scores was bit-identical.

\FloatBarrier
\section{Statistical Notes}
\label{app:stats}

\begin{itemize}
  \item \textbf{Correlation intervals} (Fisher $z$, 95\%): about $\pm0.02$ for a
        \spatialmos{} dimension ($n=1{,}227$, $r\approx0.77$), $\pm0.01$ for pooled
        \monomos{} ($n=3{,}308$) and $\pm0.05$ for the external set ($n=351$).
        Clips cluster in source groups, so group-level bootstraps would be wider.
  \item \textbf{Binomial intervals} (Wilson): about $\pm1.3$ points for noise type
        ($n=2{,}458$). Per-class recalls rest on about 410 examples each but on few
        distinct recordings for some classes.
  \item \textbf{Spoofing.} With 8{,}192 utterances per class the sampling standard
        error of an EER near 15\% is about 0.3--0.4 points; the three 4k-step
        replicas spread by 0.5 points (standard deviation). The joint run is 2.7
        points worse than the add-on to the same model and 2.1 points worse than the
        replica mean; both gaps exceed the sampling error and the replica spread.
  \item \textbf{Run-to-run variation} (earlier splits, same-seed replicate of the single-stage recipe):
        Spatial 0.005, Mono 0.001, external Mono 0.011, VoxCeleb1-O EER 0.14 points,
        noise type 3.3 points and SNR 0.01\,dB. Noise type is the noisiest metric.
  \item \textbf{Low false-acceptance rates.} We report a TPR at a fixed
        false-acceptance rate only when at least 25 negatives lie above the
        threshold: all-pairs verification at $10^{-4}$ (836 impostors) and spoofing
        at 1\% (81 bona fide utterances) qualify; VoxCeleb1-O at $10^{-4}$ (one
        impostor; 95\% interval of the true rate $1.4\cdot10^{-6}$ to $3\cdot10^{-4}$)
        does not.
  \item \textbf{Multiple comparisons.} One recipe change per launch, decided on
        validation; test numbers were never used for a decision.
\end{itemize}

\FloatBarrier
\section{Changes from the Earlier Version}
\label{app:corrections}

An earlier version of this paper (November 13, 2026) contained the statements in
\cref{tab:corrections}, which we found to be wrong or unsupported. Results not
listed (the guarantees and their numerical check, the port verification, the
verification results and, with the noise-pool caveat below, the SNR results)
stand. The design comparisons of \cref{sec:ablations} compared runs on the same
earlier test sets; we report them without their \monomos{} columns.

\begin{table}[ht]
  \caption{Changes from the earlier version.}
  \label{tab:corrections}
  \centering
  \begin{small}
  \begin{tabular}{@{}L{0.30\linewidth}L{0.66\linewidth}@{}}
    \toprule
    Earlier statement & Correction \\
    \midrule
    ``Measured under a leak-free protocol''; \monomos{} 0.829 and external 0.752 &
      The \monomos{} split leaked source speech and speakers between training and
      test (\cref{tab:leak}). Those numbers are withdrawn; on the corrected split
      the model reaches 0.864 (a different, broader test set) and 0.738 on the
      external set. \\
    \spatialmos{} split by canonical source group & Aliases across campaigns were not
      merged: 19 near-identical clips crossed splits. Fixed; \spatialmos{} is now
      0.770 on the corrected test set. \\
    Noise type on six real noise classes & A third of the traffic crops were
      near-silent recordings amplified by a median of 46\,dB, so the class was partly
      quantization noise; evaluation pools contain as few as 18 distinct recordings
      per class. Fixed by a level guard; per-class recalls remain coarse. \\
    The \score{} variance ``is a native uncertainty'' & For mid-range scores the
      predicted spread is about 0.4, the width of the training targets; it is not a
      calibrated uncertainty and should not be read as a confidence interval. \\
    The VoiceAuth token's contribution to the fused logit ``was not isolated'' &
      On an earlier single-stage model and 461 trials of internal earbud recordings,
      the fused logit is an affine function of the cosine ($9.49\cos-3.26$, $r=0.9995$): the token carries at most 0.1\% of the
      score variance. Verification is the speaker branch's cosine. \\
    Token scale $\tau$ ``initialized to 1'' & $\tau$ is initialized to $\sqrt{512}$,
      EG2's embedding scale. \\
    Enrollment tokens read the whole context (Eq.~4 of the earlier version) & In the code
      used here, enrollment tokens read only each other. Both masks satisfy
      \cref{prop:context,prop:slot,prop:enroll,prop:pad,prop:private}; only
      verification is affected. \\
    VoxCeleb1-O EER on the first 10\,s & Unchanged, but 22.3\% of the 4{,}708 trial
      utterances are longer than 10\,s and 39\% of the trials involve one, so the EER is
      not strictly comparable with full-length results. \\
    ``No dedicated add-on experiment'' (main limitation) & Run in
      \cref{sec:addon}. The figure of a transient SNR regression under joint
      fine-tuning is replaced by that experiment. \\
    $\approx$234\,GFLOP per clip & Correct for the model without enrollment; the
      released inference tool also encoded an all-zero enrollment when none was given
      ($+91$\,GFLOP). \\
    \bottomrule
  \end{tabular}
  \end{small}
\end{table}

\FloatBarrier
\section{Practitioner's Guide}
\label{app:guide}

\paragraph{Recipe: add a decision to a trained model.}
\begin{enumerate}
  \item \emph{Choose a type.} A rating or continuous quantity $\to$ \score{}; a
        yes/no question $\to$ \noul{}; a choice among $C$ classes $\to$ \choice{}.
  \item \emph{Add a slot} as a separate parameter (a matrix of extra tokens), so
        that the optimizer and weight decay never touch the trained rows.
  \item \emph{Add a private readout} and, if useful, private capacity: a layer
        mixture over the encoder taps and a pooled highway. Reading shared features
        is fine; training a shared head is not.
  \item \emph{Add a masked loss and data}, split by speaker or source. Batches
        without the new label contribute exactly zero.
  \item \emph{Freeze the base.} Load every existing parameter strictly from the
        trained checkpoint, leave the new ones at their initialization, and map the
        updates of every existing parameter to zero. Make any stage-wise loaders
        ignore the new parameters (our first joint attempt failed at initialization
        because a loader looked for them in an older checkpoint).
  \item \emph{Check} that the old outputs agree with the trained model on real
        inputs, with a tolerance near round-off rather than bitwise if checkpoints are
        converted or shapes change.
  \item \emph{Validate on deployment-like data.} Our development set had unseen
        attacks but no codecs and did not predict evaluation performance; neither
        early stopping nor its threshold transferred.
\end{enumerate}

\paragraph{Which protocol to use.} P1/P2 when existing outputs are in production
and must not move; P3 when the whole model is being revised anyway and all data can
be replayed and every task re-validated; and a new context stream (new context
tokens) followed by P3 when the new task needs information the encoder does not
carry, such as the side channel for spatial width. The guarantee then holds again
for later additions.

\paragraph{Serving patterns.} \emph{Run only what you need}: a product that needs
only SNR, noise type and spoofing includes only those three decision tokens, and by
\cref{cor:subset} its outputs equal the full pass. \emph{Cache the context, ask
later}: keep the context's keys and values; a decision asked later costs one token.

\paragraph{Inputs that only one decision may see.} Enrollment isolation generalizes
to any conditioning input that should influence one decision and no other: a
reference recording for an intrusive quality decision, a device descriptor for a
calibration decision, or a user profile for a personalization decision. Give the
input its own context tokens and mask their columns in every row except their own
and the reader decision's; \cref{prop:enroll} then guarantees that the other
decisions cannot change, whatever is supplied.

\paragraph{Pitfalls.} Batch- or sequence-level operations outside attention (batch
normalization, pooling over decision tokens, capacity-limited expert routing) break
the guarantees. Training a shared family head changes every slot of that family.
Per-slot positions after padded audio make outputs depend on padding. A masked
token's own output is meaningless and should never be read. Splits must group by
speaker and source recording, not by file name.

%% file: figures/spoof_curves.tex
\begin{tikzpicture}
  \begin{axis}[
      width=\columnwidth,
      height=4.9cm,
      xmin=0.2, xmax=6.5,
      ymode=log,
      ymin=1.3, ymax=26,
      xtick={0.5,1,2,3,4,6},
      xticklabels={0.5,1,2,3,4,6},
      ytick={1.5,2,3,5,10,15,20},
      yticklabels={1.5,2,3,5,10,15,20},
      xlabel={training step (thousands)},
      ylabel={EER (\%)},
      tick label style={font=\scriptsize},
      label style={font=\scriptsize},
      ymajorgrids=true,
      xmajorgrids=true,
      grid style={line width=0.2pt, draw=black!12},
      axis line style={draw=black!50},
      legend style={font=\scriptsize, draw=none, fill=none,
                    at={(0.5,-0.30)}, anchor=north,
                    legend columns=1, row sep=-1pt},
      legend cell align=left,
    ]
    \addlegendimage{color=plotblue, line width=0.8pt, mark=*, mark size=1.2pt}
    \addlegendentry{add-on, earlier-split model (C1--C5)}
    \addlegendimage{color=plotgreen, line width=0.8pt, mark=diamond*, mark size=1.8pt}
    \addlegendentry{add-on, headline model (D)}
    \addlegendimage{color=plotorange, line width=0.8pt, mark=square*, mark size=1.2pt}
    \addlegendentry{joint (B2)}
    \addlegendimage{only marks, mark=*, mark size=2.4pt, color=black!60}
    \addlegendentry{evaluation, final step}

    \addplot[color=plotblue, line width=0.6pt, mark=*, mark size=1.1pt, forget plot]
      coordinates {(1,3.03) (2,4.20) (3,3.71) (4,3.52)};
    \addplot[color=plotblue, line width=0.6pt, mark=square*, mark size=1.0pt, forget plot]
      coordinates {(1,1.61) (2,8.54) (3,5.42) (4,3.71)};
    \addplot[color=plotblue, line width=0.6pt, mark=triangle*, mark size=1.4pt, forget plot]
      coordinates {(1,1.71) (2,2.39) (3,3.52) (4,3.47)};
    \addplot[color=plotblue!60, line width=0.6pt, mark=pentagon*, mark size=1.3pt, forget plot]
      coordinates {(0.5,6.15) (1,3.22)};
    \addplot[color=plotblue!60, line width=0.6pt, mark=otimes*, mark size=1.3pt, forget plot]
      coordinates {(0.5,1.95) (1,2.69)};
    \addplot[color=plotgreen, line width=0.9pt, mark=diamond*, mark size=1.8pt, forget plot]
      coordinates {(1,2.69) (2,2.64) (3,3.56) (4,3.61)};
    \addplot[color=plotorange, line width=0.9pt, mark=square*, mark size=1.2pt, forget plot]
      coordinates {(2,3.42) (4,2.69) (6,3.71)};

    \addplot[only marks, color=plotblue, mark=*, mark size=2.2pt, forget plot]
      coordinates {(3.85,14.04)};
    \addplot[only marks, color=plotblue, mark=square*, mark size=2.0pt, forget plot]
      coordinates {(3.95,15.04)};
    \addplot[only marks, color=plotblue, mark=triangle*, mark size=2.6pt, forget plot]
      coordinates {(4.05,14.48)};
    \addplot[only marks, color=plotblue!60, mark=pentagon*, mark size=2.4pt, forget plot]
      coordinates {(0.92,14.89)};
    \addplot[only marks, color=plotblue!60, mark=otimes*, mark size=2.4pt, forget plot]
      coordinates {(1.08,14.05)};
    \addplot[only marks, color=plotgreen, mark=diamond*, mark size=3.0pt, forget plot]
      coordinates {(4.2,13.94)};
    \addplot[only marks, color=plotorange, mark=square*, mark size=2.2pt, forget plot]
      coordinates {(6,16.61)};

  \end{axis}
\end{tikzpicture}

%% file: references.bib
@article{qwenaudiojev2026,
  author    = {Chen, Peixin and Chen, Zhigao and Fan, Zhiyun and Fang, Ying and Gao, Zhifu and Gu, Qing and He, Jiajun and Jing, Kangqi and Li, Xiangang and Li, Yalin and Liu, Baiji and Liu, Ying and Liu, Zhaoci and Peng, Yuezhang and Peng, Zhendong and Pu, Yu and Wang, Peiyao and Wang, Wupeng and Wu, Yuzhong and Xiao, Yunchong and Yang, Nan and Yu, Renjie},
  title     = {{Qwen-Audio-Jev}: A Unified Interface for Audio Decisions},
  journal   = {arXiv preprint arXiv:2610.21614},
  year      = {2026},
  url       = {https://arxiv.org/abs/2610.21614}
}

@article{embeddinggemma2_2026,
  author    = {Schechter Vera, Henrique and Dua, Sahil and {EmbeddingGemma Team}},
  title     = {{EmbeddingGemma} 2: Unified and Efficient Multimodal Representations},
  journal   = {arXiv preprint arXiv:2610.37364},
  year      = {2026},
  url       = {https://arxiv.org/abs/2610.37364}
}

@article{vera2025embeddinggemma,
  author    = {Schechter Vera, Henrique and Dua, Sahil and {EmbeddingGemma Team}},
  title     = {{EmbeddingGemma}: Powerful and Lightweight Text Representations},
  journal   = {arXiv preprint arXiv:2509.20354},
  year      = {2025},
  url       = {https://arxiv.org/abs/2509.20354}
}

@article{gemma4_2026,
  author    = {{Gemma Team}},
  title     = {{Gemma} 4 Technical Report},
  journal   = {arXiv preprint arXiv:2607.02770},
  year      = {2026},
  url       = {https://arxiv.org/abs/2607.02770}
}

@article{chu2023qwenaudio,
  author    = {Chu, Yunfei and Xu, Jin and Zhou, Xiaohuan and Yang, Qian and Zhang, Shiliang and Yan, Zhijie and Zhou, Chang and Zhou, Jingren},
  title     = {{Qwen-Audio}: Advancing Universal Audio Understanding via Unified Large-Scale Audio-Language Models},
  journal   = {arXiv preprint arXiv:2311.07919},
  year      = {2023},
  url       = {https://arxiv.org/abs/2311.07919}
}

@inproceedings{tang2024salmonn,
  author    = {Tang, Changli and Yu, Wenyi and Sun, Guangzhi and Chen, Xianzhao and Tan, Tian and Li, Wei and Lu, Lu and Ma, Zejun and Zhang, Chao},
  title     = {{SALMONN}: Towards Generic Hearing Abilities for Large Language Models},
  booktitle = {International Conference on Learning Representations},
  year      = {2024},
  publisher = {OpenReview.net}
}

@inproceedings{gong2024ltu,
  author    = {Gong, Yuan and Luo, Hongyin and Liu, Alexander H. and Karlinsky, Leonid and Glass, James R.},
  title     = {Listen, Think, and Understand},
  booktitle = {International Conference on Learning Representations},
  year      = {2024},
  publisher = {OpenReview.net}
}

@inproceedings{yang2021superb,
  author    = {Yang, Shu-wen and Chi, Po-Han and Chuang, Yung-Sung and Lai, Cheng-I Jeff and Lakhotia, Kushal and Lin, Yist Y. and Liu, Andy T. and Shi, Jiatong and Chang, Xuankai and Lin, Guan-Ting and Huang, Tzu-Hsien and Tseng, Wei-Cheng and Lee, Ko-tik and Liu, Da-Rong and Huang, Zili and Dong, Shuyan and Li, Shang-Wen and Watanabe, Shinji and Mohamed, Abdelrahman and Lee, Hung-yi},
  title     = {{SUPERB}: Speech Processing Universal {PERformance} Benchmark},
  booktitle = {Proc. Interspeech 2021},
  pages     = {1194--1198},
  year      = {2021},
  publisher = {ISCA},
  doi       = {10.21437/Interspeech.2021-1775}
}

@inproceedings{elizalde2023clap,
  author    = {Elizalde, Benjamin and Deshmukh, Soham and Al Ismail, Mahmoud and Wang, Huaming},
  title     = {{CLAP}: Learning Audio Concepts from Natural Language Supervision},
  booktitle = {ICASSP 2023 -- 2023 IEEE International Conference on Acoustics, Speech and Signal Processing (ICASSP)},
  pages     = {1--5},
  year      = {2023},
  publisher = {IEEE},
  doi       = {10.1109/ICASSP49357.2023.10095889}
}

@inproceedings{girdhar2023imagebind,
  author    = {Girdhar, Rohit and El-Nouby, Alaaeldin and Liu, Zhuang and Singh, Mannat and Alwala, Kalyan Vasudev and Joulin, Armand and Misra, Ishan},
  title     = {{ImageBind}: One Embedding Space to Bind Them All},
  booktitle = {2023 IEEE/CVF Conference on Computer Vision and Pattern Recognition (CVPR)},
  pages     = {15180--15190},
  year      = {2023},
  publisher = {IEEE},
  doi       = {10.1109/CVPR52729.2023.01457}
}

@inproceedings{gong2023whisperat,
  author    = {Gong, Yuan and Khurana, Sameer and Karlinsky, Leonid and Glass, James},
  title     = {{Whisper-AT}: Noise-Robust Automatic Speech Recognizers are Also Strong General Audio Event Taggers},
  booktitle = {Proc. Interspeech 2023},
  pages     = {2798--2802},
  year      = {2023},
  publisher = {ISCA},
  doi       = {10.21437/Interspeech.2023-2193}
}

@inproceedings{lavechin2023brouhaha,
  author    = {Lavechin, Marvin and M{\'e}tais, Marianne and Titeux, Hadrien and Boissonnet, Alodie and Copet, Jade and Rivi{\`e}re, Morgane and Bergelson, Elika and Cristia, Alejandrina and Dupoux, Emmanuel and Bredin, Herv{\'e}},
  title     = {Brouhaha: Multi-Task Training for Voice Activity Detection, Speech-to-Noise Ratio, and {C50} Room Acoustics Estimation},
  booktitle = {2023 IEEE Automatic Speech Recognition and Understanding Workshop (ASRU)},
  pages     = {1--7},
  year      = {2023},
  publisher = {IEEE},
  doi       = {10.1109/ASRU57964.2023.10389718}
}

@article{chen2022wavlm,
  author    = {Chen, Sanyuan and Wang, Chengyi and Chen, Zhengyang and Wu, Yu and Liu, Shujie and Chen, Zhuo and Li, Jinyu and Kanda, Naoyuki and Yoshioka, Takuya and Xiao, Xiong and Wu, Jian and Zhou, Long and Ren, Shuo and Qian, Yanmin and Qian, Yao and Wu, Jian and Zeng, Michael and Yu, Xiangzhan and Wei, Furu},
  title     = {{WavLM}: Large-Scale Self-Supervised Pre-Training for Full Stack Speech Processing},
  journal   = {IEEE Journal of Selected Topics in Signal Processing},
  volume    = {16},
  number    = {6},
  pages     = {1505--1518},
  year      = {2022},
  publisher = {IEEE},
  doi       = {10.1109/JSTSP.2022.3188113}
}

@inproceedings{gulati2020conformer,
  author    = {Gulati, Anmol and Qin, James and Chiu, Chung-Cheng and Parmar, Niki and Zhang, Yu and Yu, Jiahui and Han, Wei and Wang, Shibo and Zhang, Zhengdong and Wu, Yonghui and Pang, Ruoming},
  title     = {{Conformer}: Convolution-augmented Transformer for Speech Recognition},
  booktitle = {Proc. Interspeech 2020},
  pages     = {5036--5040},
  year      = {2020},
  publisher = {ISCA},
  doi       = {10.21437/Interspeech.2020-3015}
}

@inproceedings{wu2024qalign,
  author    = {Wu, Haoning and Zhang, Zicheng and Zhang, Weixia and Chen, Chaofeng and Liao, Liang and Li, Chunyi and Gao, Yixuan and Wang, Annan and Zhang, Erli and Sun, Wenxiu and Yan, Qiong and Min, Xiongkuo and Zhai, Guangtao and Lin, Weisi},
  title     = {{Q-Align}: Teaching {LMMs} for Visual Scoring via Discrete Text-Defined Levels},
  booktitle = {Proceedings of the 41st International Conference on Machine Learning},
  series    = {Proceedings of Machine Learning Research},
  volume    = {235},
  pages     = {54015--54029},
  year      = {2024},
  publisher = {PMLR}
}

@inproceedings{you2025deqa,
  author    = {You, Zhiyuan and Cai, Xin and Gu, Jinjin and Xue, Tianfan and Dong, Chao},
  title     = {Teaching Large Language Models to Regress Accurate Image Quality Scores Using Score Distribution},
  booktitle = {2025 IEEE/CVF Conference on Computer Vision and Pattern Recognition (CVPR)},
  pages     = {14483--14494},
  year      = {2025},
  publisher = {IEEE},
  doi       = {10.1109/CVPR52734.2025.01350}
}

@inproceedings{reddy2022dnsmos,
  author    = {Reddy, Chandan K. A. and Gopal, Vishak and Cutler, Ross},
  title     = {{DNSMOS} {P.835}: A Non-Intrusive Perceptual Objective Speech Quality Metric to Evaluate Noise Suppressors},
  booktitle = {ICASSP 2022 -- 2022 IEEE International Conference on Acoustics, Speech and Signal Processing (ICASSP)},
  pages     = {886--890},
  year      = {2022},
  publisher = {IEEE},
  doi       = {10.1109/ICASSP43922.2022.9746108}
}

@inproceedings{mittag2021nisqa,
  author    = {Mittag, Gabriel and Naderi, Babak and Chehadi, Assmaa and M{\"o}ller, Sebastian},
  title     = {{NISQA}: A Deep {CNN}-Self-Attention Model for Multidimensional Speech Quality Prediction with Crowdsourced Datasets},
  booktitle = {Proc. Interspeech 2021},
  pages     = {2127--2131},
  year      = {2021},
  publisher = {ISCA},
  doi       = {10.21437/Interspeech.2021-299}
}

@inproceedings{saeki2022utmos,
  author    = {Saeki, Takaaki and Xin, Detai and Nakata, Wataru and Koriyama, Tomoki and Takamichi, Shinnosuke and Saruwatari, Hiroshi},
  title     = {{UTMOS}: {UTokyo-SaruLab} System for {VoiceMOS} Challenge 2022},
  booktitle = {Proc. Interspeech 2022},
  pages     = {4521--4525},
  year      = {2022},
  publisher = {ISCA},
  doi       = {10.21437/Interspeech.2022-439}
}

@inproceedings{imani2018distributional,
  author    = {Imani, Ehsan and White, Martha},
  title     = {Improving Regression Performance with Distributional Losses},
  booktitle = {Proceedings of the 35th International Conference on Machine Learning},
  series    = {Proceedings of Machine Learning Research},
  volume    = {80},
  pages     = {2157--2166},
  year      = {2018},
  publisher = {PMLR}
}

@inproceedings{farebrother2024stop,
  author    = {Farebrother, Jesse and Orbay, Jordi and Vuong, Quan and Ali Taiga, Adrien and Chebotar, Yevgen and Xiao, Ted and Irpan, Alex and Levine, Sergey and Castro, Pablo Samuel and Faust, Aleksandra and Kumar, Aviral and Agarwal, Rishabh},
  title     = {Stop Regressing: Training Value Functions via Classification for Scalable Deep {RL}},
  booktitle = {Proceedings of the 41st International Conference on Machine Learning},
  series    = {Proceedings of Machine Learning Research},
  volume    = {235},
  pages     = {13049--13071},
  year      = {2024},
  publisher = {PMLR}
}

@article{flessner2017bamq,
  author    = {Fle{\ss}ner, Jan-Hendrik and Huber, Rainer and Ewert, Stephan D.},
  title     = {Assessment and Prediction of Binaural Aspects of Audio Quality},
  journal   = {Journal of the Audio Engineering Society},
  volume    = {65},
  number    = {11},
  pages     = {929--942},
  year      = {2017},
  publisher = {Audio Engineering Society},
  doi       = {10.17743/jaes.2017.0037}
}

@article{flessner2019mobiq,
  author    = {Fle{\ss}ner, Jan-Hendrik and Biberger, Thomas and Ewert, Stephan D.},
  title     = {Subjective and Objective Assessment of Monaural and Binaural Aspects of Audio Quality},
  journal   = {IEEE/ACM Transactions on Audio, Speech, and Language Processing},
  volume    = {27},
  number    = {7},
  pages     = {1112--1125},
  year      = {2019},
  publisher = {IEEE},
  doi       = {10.1109/TASLP.2019.2904850}
}

@article{narbutt2020ambiqual,
  author    = {Narbutt, Miroslaw and Skoglund, Jan and Allen, Andrew and Chinen, Michael and Barry, Dan and Hines, Andrew},
  title     = {{AMBIQUAL}: Towards a Quality Metric for Headphone Rendered Compressed {Ambisonic} Spatial Audio},
  journal   = {Applied Sciences},
  volume    = {10},
  number    = {9},
  pages     = {3188},
  year      = {2020},
  publisher = {MDPI},
  doi       = {10.3390/app10093188}
}

@article{binaqual2025,
  author    = {Shariat Panah, Davoud and Barry, Dan and Ragano, Alessandro and Skoglund, Jan and Hines, Andrew},
  title     = {{BINAQUAL}: A Full-Reference Objective Localization Similarity Metric for Binaural Audio},
  journal   = {Journal of the Audio Engineering Society},
  volume    = {74},
  number    = {1/2},
  pages     = {20--34},
  year      = {2026},
  publisher = {Audio Engineering Society},
  doi       = {10.17743/jaes.2022.0243}
}

@inproceedings{manocha2022saqam,
  author    = {Manocha, Pranay and Kumar, Anurag and Xu, Buye and Menon, Anjali and Gebru, Israel Degene and Ithapu, Vamsi Krishna and Calamia, Paul},
  title     = {{SAQAM}: Spatial Audio Quality Assessment Metric},
  booktitle = {Proc. Interspeech 2022},
  pages     = {649--653},
  year      = {2022},
  publisher = {ISCA},
  doi       = {10.21437/Interspeech.2022-406}
}

@article{knapp1976gcc,
  author    = {Knapp, C. and Carter, G.},
  title     = {The Generalized Correlation Method for Estimation of Time Delay},
  journal   = {IEEE Transactions on Acoustics, Speech, and Signal Processing},
  volume    = {24},
  number    = {4},
  pages     = {320--327},
  year      = {1976},
  publisher = {IEEE},
  doi       = {10.1109/TASSP.1976.1162830}
}

@inproceedings{desplanques2020ecapa,
  author    = {Desplanques, Brecht and Thienpondt, Jenthe and Demuynck, Kris},
  title     = {{ECAPA-TDNN}: Emphasized Channel Attention, Propagation and Aggregation in {TDNN} Based Speaker Verification},
  booktitle = {Proc. Interspeech 2020},
  pages     = {3830--3834},
  year      = {2020},
  publisher = {ISCA},
  doi       = {10.21437/Interspeech.2020-2650}
}

@inproceedings{matejka2017asnorm,
  author    = {Mat{\v{e}}jka, Pavel and Novotn{\'y}, Ond{\v{r}}ej and Plchot, Old{\v{r}}ich and Burget, Luk{\'a}{\v{s}} and Diez S{\'a}nchez, Mireia and {\v{C}}ernock{\'y}, Jan},
  title     = {Analysis of Score Normalization in Multilingual Speaker Recognition},
  booktitle = {Proc. Interspeech 2017},
  pages     = {1567--1571},
  year      = {2017},
  publisher = {ISCA},
  doi       = {10.21437/Interspeech.2017-803}
}

@inproceedings{zhang2022mfaconformer,
  author    = {Zhang, Yang and Lv, Zhiqiang and Wu, Haibin and Zhang, Shanshan and Hu, Pengfei and Wu, Zhiyong and Lee, Hung-yi and Meng, Helen},
  title     = {{MFA-Conformer}: Multi-scale Feature Aggregation {Conformer} for Automatic Speaker Verification},
  booktitle = {Proc. Interspeech 2022},
  pages     = {306--310},
  year      = {2022},
  publisher = {ISCA},
  doi       = {10.21437/Interspeech.2022-563}
}

@inproceedings{cai2023asrconformer,
  author    = {Cai, Danwei and Wang, Weiqing and Li, Ming and Xia, Rui and Huang, Chuanzeng},
  title     = {Pretraining {Conformer} with {ASR} for Speaker Verification},
  booktitle = {ICASSP 2023 -- 2023 IEEE International Conference on Acoustics, Speech and Signal Processing (ICASSP)},
  pages     = {1--5},
  year      = {2023},
  publisher = {IEEE},
  doi       = {10.1109/ICASSP49357.2023.10096659}
}

@inproceedings{okabe2018attentive,
  author    = {Okabe, Koji and Koshinaka, Takafumi and Shinoda, Koichi},
  title     = {Attentive Statistics Pooling for Deep Speaker Embedding},
  booktitle = {Proc. Interspeech 2018},
  pages     = {2252--2256},
  year      = {2018},
  publisher = {ISCA},
  doi       = {10.21437/Interspeech.2018-993}
}

@inproceedings{deng2019arcface,
  author    = {Deng, Jiankang and Guo, Jia and Xue, Niannan and Zafeiriou, Stefanos},
  title     = {{ArcFace}: Additive Angular Margin Loss for Deep Face Recognition},
  booktitle = {2019 IEEE/CVF Conference on Computer Vision and Pattern Recognition (CVPR)},
  pages     = {4685--4694},
  year      = {2019},
  publisher = {IEEE},
  doi       = {10.1109/CVPR.2019.00482}
}

@inproceedings{nagrani2017voxceleb,
  author    = {Nagrani, Arsha and Chung, Joon Son and Zisserman, Andrew},
  title     = {{VoxCeleb}: A Large-Scale Speaker Identification Dataset},
  booktitle = {Proc. Interspeech 2017},
  pages     = {2616--2620},
  year      = {2017},
  publisher = {ISCA},
  doi       = {10.21437/Interspeech.2017-950}
}

@inproceedings{chung2018voxceleb2,
  author    = {Chung, Joon Son and Nagrani, Arsha and Zisserman, Andrew},
  title     = {{VoxCeleb2}: Deep Speaker Recognition},
  booktitle = {Proc. Interspeech 2018},
  pages     = {1086--1090},
  year      = {2018},
  publisher = {ISCA},
  doi       = {10.21437/Interspeech.2018-1929}
}

@inproceedings{carion2020detr,
  author    = {Carion, Nicolas and Massa, Francisco and Synnaeve, Gabriel and Usunier, Nicolas and Kirillov, Alexander and Zagoruyko, Sergey},
  title     = {End-to-End Object Detection with Transformers},
  booktitle = {Computer Vision -- ECCV 2020},
  series    = {Lecture Notes in Computer Science},
  volume    = {12346},
  pages     = {213--229},
  year      = {2020},
  publisher = {Springer},
  doi       = {10.1007/978-3-030-58452-8_13}
}

@inproceedings{jaegle2022perceiverio,
  author    = {Jaegle, Andrew and Borgeaud, Sebastian and Alayrac, Jean-Baptiste and Doersch, Carl and Ionescu, Catalin and Ding, David and Koppula, Skanda and Zoran, Daniel and Brock, Andrew and Shelhamer, Evan and H{\'e}naff, Olivier J. and Botvinick, Matthew M. and Zisserman, Andrew and Vinyals, Oriol and Carreira, Jo{\~a}o},
  title     = {{Perceiver IO}: A General Architecture for Structured Inputs \& Outputs},
  booktitle = {International Conference on Learning Representations},
  year      = {2022},
  publisher = {OpenReview.net}
}

@inproceedings{li2023blip2,
  author    = {Li, Junnan and Li, Dongxu and Savarese, Silvio and Hoi, Steven},
  title     = {{BLIP-2}: Bootstrapping Language-Image Pre-training with Frozen Image Encoders and Large Language Models},
  booktitle = {Proceedings of the 40th International Conference on Machine Learning},
  series    = {Proceedings of Machine Learning Research},
  volume    = {202},
  pages     = {19730--19742},
  year      = {2023},
  publisher = {PMLR}
}

@inproceedings{darcet2024registers,
  author    = {Darcet, Timoth{\'e}e and Oquab, Maxime and Mairal, Julien and Bojanowski, Piotr},
  title     = {Vision Transformers Need Registers},
  booktitle = {International Conference on Learning Representations},
  year      = {2024},
  publisher = {OpenReview.net}
}

@inproceedings{ridnik2023mldecoder,
  author    = {Ridnik, Tal and Sharir, Gilad and Ben-Cohen, Avi and Ben-Baruch, Emanuel and Noy, Asaf},
  title     = {{ML-Decoder}: Scalable and Versatile Classification Head},
  booktitle = {2023 IEEE/CVF Winter Conference on Applications of Computer Vision (WACV)},
  pages     = {32--41},
  year      = {2023},
  publisher = {IEEE},
  doi       = {10.1109/WACV56688.2023.00012}
}

@inproceedings{ratner2023pcw,
  author    = {Ratner, Nir and Levine, Yoav and Belinkov, Yonatan and Ram, Ori and Magar, Inbal and Abend, Omri and Karpas, Ehud and Shashua, Amnon and Leyton-Brown, Kevin and Shoham, Yoav},
  title     = {Parallel Context Windows for Large Language Models},
  booktitle = {Proceedings of the 61st Annual Meeting of the Association for Computational Linguistics (Volume 1: Long Papers)},
  pages     = {6383--6402},
  year      = {2023},
  publisher = {Association for Computational Linguistics},
  doi       = {10.18653/v1/2023.acl-long.352}
}

@inproceedings{kusupati2022matryoshka,
  author    = {Kusupati, Aditya and Bhatt, Gantavya and Rege, Aniket and Wallingford, Matthew and Sinha, Aditya and Ramanujan, Vivek and Howard-Snyder, William and Chen, Kaifeng and Kakade, Sham and Jain, Prateek and Farhadi, Ali},
  title     = {Matryoshka Representation Learning},
  booktitle = {Advances in Neural Information Processing Systems},
  volume    = {35},
  pages     = {30233--30249},
  year      = {2022},
  publisher = {Curran Associates, Inc.},
  doi       = {10.52202/068431-2192}
}

@inproceedings{lee2019settransformer,
  author    = {Lee, Juho and Lee, Yoonho and Kim, Jungtaek and Kosiorek, Adam and Choi, Seungjin and Teh, Yee Whye},
  title     = {{Set Transformer}: A Framework for Attention-based Permutation-Invariant Neural Networks},
  booktitle = {Proceedings of the 36th International Conference on Machine Learning},
  series    = {Proceedings of Machine Learning Research},
  volume    = {97},
  pages     = {3744--3753},
  year      = {2019},
  publisher = {PMLR}
}

@inproceedings{vaswani2017attention,
  author    = {Vaswani, Ashish and Shazeer, Noam and Parmar, Niki and Uszkoreit, Jakob and Jones, Llion and Gomez, Aidan N. and Kaiser, {\L}ukasz and Polosukhin, Illia},
  title     = {Attention is All you Need},
  booktitle = {Advances in Neural Information Processing Systems},
  volume    = {30},
  pages     = {5998--6008},
  year      = {2017},
  publisher = {Curran Associates, Inc.}
}

@article{su2024roformer,
  author    = {Su, Jianlin and Ahmed, Murtadha and Lu, Yu and Pan, Shengfeng and Bo, Wen and Liu, Yunfeng},
  title     = {{RoFormer}: Enhanced Transformer with Rotary Position Embedding},
  journal   = {Neurocomputing},
  volume    = {568},
  pages     = {127063},
  year      = {2024},
  publisher = {Elsevier},
  doi       = {10.1016/j.neucom.2023.127063}
}

@inproceedings{houlsby2019adapters,
  author    = {Houlsby, Neil and Giurgiu, Andrei and Jastrzebski, Stanislaw and Morrone, Bruna and De Laroussilhe, Quentin and Gesmundo, Andrea and Attariyan, Mona and Gelly, Sylvain},
  title     = {Parameter-Efficient Transfer Learning for {NLP}},
  booktitle = {Proceedings of the 36th International Conference on Machine Learning},
  series    = {Proceedings of Machine Learning Research},
  volume    = {97},
  pages     = {2790--2799},
  year      = {2019},
  publisher = {PMLR}
}

@inproceedings{li2021prefix,
  author    = {Li, Xiang Lisa and Liang, Percy},
  title     = {Prefix-Tuning: Optimizing Continuous Prompts for Generation},
  booktitle = {Proceedings of the 59th Annual Meeting of the Association for Computational Linguistics and the 11th International Joint Conference on Natural Language Processing (Volume 1: Long Papers)},
  pages     = {4582--4597},
  year      = {2021},
  publisher = {Association for Computational Linguistics},
  doi       = {10.18653/v1/2021.acl-long.353}
}

@inproceedings{lester2021prompt,
  author    = {Lester, Brian and Al-Rfou, Rami and Constant, Noah},
  title     = {The Power of Scale for Parameter-Efficient Prompt Tuning},
  booktitle = {Proceedings of the 2021 Conference on Empirical Methods in Natural Language Processing},
  pages     = {3045--3059},
  year      = {2021},
  publisher = {Association for Computational Linguistics},
  doi       = {10.18653/v1/2021.emnlp-main.243}
}

@inproceedings{hu2022lora,
  author    = {Hu, Edward J. and Shen, Yelong and Wallis, Phillip and Allen-Zhu, Zeyuan and Li, Yuanzhi and Wang, Shean and Wang, Lu and Chen, Weizhu},
  title     = {{LoRA}: Low-Rank Adaptation of Large Language Models},
  booktitle = {International Conference on Learning Representations},
  year      = {2022},
  publisher = {OpenReview.net}
}

@inproceedings{zhang2020sidetuning,
  author    = {Zhang, Jeffrey O. and Sax, Alexander and Zamir, Amir and Guibas, Leonidas and Malik, Jitendra},
  title     = {Side-Tuning: A Baseline for Network Adaptation via Additive Side Networks},
  booktitle = {Computer Vision -- ECCV 2020},
  series    = {Lecture Notes in Computer Science},
  volume    = {12348},
  pages     = {698--714},
  year      = {2020},
  publisher = {Springer},
  doi       = {10.1007/978-3-030-58580-8_41}
}

@article{rusu2016progressive,
  author    = {Rusu, Andrei A. and Rabinowitz, Neil C. and Desjardins, Guillaume and Soyer, Hubert and Kirkpatrick, James and Kavukcuoglu, Koray and Pascanu, Razvan and Hadsell, Raia},
  title     = {Progressive Neural Networks},
  journal   = {arXiv preprint arXiv:1606.04671},
  year      = {2016},
  url       = {https://arxiv.org/abs/1606.04671}
}

@article{kirkpatrick2017ewc,
  author    = {Kirkpatrick, James and Pascanu, Razvan and Rabinowitz, Neil and Veness, Joel and Desjardins, Guillaume and Rusu, Andrei A. and Milan, Kieran and Quan, John and Ramalho, Tiago and Grabska-Barwinska, Agnieszka and Hassabis, Demis and Clopath, Claudia and Kumaran, Dharshan and Hadsell, Raia},
  title     = {Overcoming Catastrophic Forgetting in Neural Networks},
  journal   = {Proceedings of the National Academy of Sciences},
  volume    = {114},
  number    = {13},
  pages     = {3521--3526},
  year      = {2017},
  publisher = {National Academy of Sciences},
  doi       = {10.1073/pnas.1611835114}
}

@incollection{mccloskey1989catastrophic,
  author    = {McCloskey, Michael and Cohen, Neal J.},
  title     = {Catastrophic Interference in Connectionist Networks: The Sequential Learning Problem},
  editor    = {Bower, Gordon H.},
  booktitle = {Psychology of Learning and Motivation},
  volume    = {24},
  pages     = {109--165},
  year      = {1989},
  publisher = {Academic Press},
  doi       = {10.1016/S0079-7421(08)60536-8}
}

@inproceedings{kumar2022lpft,
  author    = {Kumar, Ananya and Raghunathan, Aditi and Jones, Robbie Matthew and Ma, Tengyu and Liang, Percy},
  title     = {Fine-Tuning can Distort Pretrained Features and Underperform Out-of-Distribution},
  booktitle = {International Conference on Learning Representations},
  year      = {2022},
  publisher = {OpenReview.net}
}

@inproceedings{kendall2018multitask,
  author    = {Kendall, Alex and Gal, Yarin and Cipolla, Roberto},
  title     = {Multi-task Learning Using Uncertainty to Weigh Losses for Scene Geometry and Semantics},
  booktitle = {2018 IEEE/CVF Conference on Computer Vision and Pattern Recognition},
  pages     = {7482--7491},
  year      = {2018},
  publisher = {IEEE},
  doi       = {10.1109/CVPR.2018.00781}
}

@inproceedings{kurin2022unitary,
  author    = {Kurin, Vitaly and De Palma, Alessandro and Kostrikov, Ilya and Whiteson, Shimon and Mudigonda, Pawan K.},
  title     = {In Defense of the Unitary Scalarization for Deep Multi-Task Learning},
  booktitle = {Advances in Neural Information Processing Systems},
  volume    = {35},
  pages     = {12169--12183},
  year      = {2022},
  publisher = {Curran Associates, Inc.},
  doi       = {10.52202/068431-0884}
}

@inproceedings{loshchilov2019adamw,
  author    = {Loshchilov, Ilya and Hutter, Frank},
  title     = {Decoupled Weight Decay Regularization},
  booktitle = {International Conference on Learning Representations},
  year      = {2019},
  publisher = {OpenReview.net}
}

@inproceedings{wang2024asvspoof5,
  author    = {Wang, Xin and Delgado, H{\'e}ctor and Tak, Hemlata and Jung, Jee-weon and Shim, Hye-jin and Todisco, Massimiliano and Kukanov, Ivan and Liu, Xuechen and Sahidullah, Md and Kinnunen, Tomi and Evans, Nicholas and Lee, Kong Aik and Yamagishi, Junichi},
  title     = {{ASVspoof} 5: Crowdsourced Speech Data, Deepfakes, and Adversarial Attacks at Scale},
  booktitle = {The Automatic Speaker Verification Spoofing Countermeasures Workshop (ASVspoof 2024)},
  year      = {2024},
  note      = {arXiv:2408.08739},
  url       = {https://arxiv.org/abs/2408.08739}
}

@inproceedings{jung2022aasist,
  author    = {Jung, Jee-weon and Heo, Hee-Soo and Tak, Hemlata and Shim, Hye-jin and Chung, Joon Son and Lee, Bong-Jin and Yu, Ha-Jin and Evans, Nicholas},
  title     = {{AASIST}: Audio Anti-Spoofing Using Integrated Spectro-Temporal Graph Attention Networks},
  booktitle = {ICASSP 2022 -- 2022 IEEE International Conference on Acoustics, Speech and Signal Processing (ICASSP)},
  year      = {2022},
  publisher = {IEEE},
  doi       = {10.1109/ICASSP43922.2022.9747766}
}

@inproceedings{tak2021rawnet2,
  author    = {Tak, Hemlata and Patino, Jose and Todisco, Massimiliano and Nautsch, Andreas and Evans, Nicholas and Larcher, Anthony},
  title     = {End-to-End Anti-Spoofing with {RawNet2}},
  booktitle = {ICASSP 2021 -- 2021 IEEE International Conference on Acoustics, Speech and Signal Processing (ICASSP)},
  year      = {2021},
  publisher = {IEEE},
  doi       = {10.1109/ICASSP39728.2021.9414234}
}

@inproceedings{tak2022rawboost,
  author    = {Tak, Hemlata and Kamble, Madhu and Patino, Jose and Todisco, Massimiliano and Evans, Nicholas},
  title     = {{RawBoost}: A Raw Data Boosting and Augmentation Method Applied to Automatic Speaker Verification Anti-Spoofing},
  booktitle = {ICASSP 2022 -- 2022 IEEE International Conference on Acoustics, Speech and Signal Processing (ICASSP)},
  year      = {2022},
  publisher = {IEEE},
  doi       = {10.1109/ICASSP43922.2022.9746213}
}

@inproceedings{tak2022wav2vec,
  author    = {Tak, Hemlata and Todisco, Massimiliano and Wang, Xin and Jung, Jee-weon and Yamagishi, Junichi and Evans, Nicholas},
  title     = {Automatic Speaker Verification Spoofing and Deepfake Detection Using wav2vec 2.0 and Data Augmentation},
  booktitle = {The Speaker and Language Recognition Workshop (Odyssey 2022)},
  year      = {2022},
  publisher = {ISCA},
  doi       = {10.21437/Odyssey.2022-16}
}
